\documentclass[journal]{IEEEtran}
\ifdefined\pdfmapfile
  \pdfmapfile{+lm.map}\pdfmapfile{+cm.map}
  \pdfmapfile{+cmextra.map}\pdfmapfile{+symbols.map}
\fi
\usepackage[T1]{fontenc}
\usepackage{lmodern}
\usepackage{microtype}
\usepackage{amsmath,amssymb,amsthm,mathtools}
\usepackage{booktabs,array,graphicx}
\usepackage{tikz,pgfplots}
\pgfplotsset{compat=1.18}
\usepackage{cite}
\usepackage[hidelinks]{hyperref}
\hypersetup{pdftitle={On the Tightness of the Zhang--Berger Region for Two-Description Coding},pdfsubject={Multiple description coding; exact separation and a certified counterexample}}
\newtheorem{theorem}{Theorem}
\newtheorem{lemma}{Lemma}

\theoremstyle{remark}

\newcommand{\E}{\mathbb E}
\newcommand{\R}{\mathbb R}
\newcommand{\one}{\mathbf 1}
\newcommand{\X}{\mathcal X}
\newcommand{\A}{\mathcal A}
\newcommand{\B}{\mathcal B}

\newcommand{\calR}{\mathcal R}
\newcommand{\ZB}{\mathrm{ZB}}
\newcommand{\EGC}{\mathrm{EGC}}
\newcommand{\op}{\mathrm{op}}
\newcommand{\supp}{\operatorname{supp}}
\newcommand{\diag}{\operatorname{diag}}
\newcommand{\KL}{D}
\newcommand{\hb}{h_{\mathrm b}}
\newcommand{\norm}[1]{\lVert#1\rVert}
\newcommand{\ip}[2]{\langle#1,#2\rangle}
\newcommand{\F}{\mathcal F}
\newcommand{\J}{\mathcal J}
\newcommand{\Q}{\mathcal Q}

\newcommand{\smallgap}{1.22709\times10^{-6}}
\allowdisplaybreaks[1]
\begin{document}
\title{On the Tightness of the Zhang--Berger Region for Two-Description Coding}
\author{Chris Brolin, Jun Chen, Yi Liu\thanks{Chris Brolin is with the Civilization Institute (e-mail: chris@civ.institute). }\thanks{Jun Chen is with the Department  of Electrical and Computer Engineering, McMaster University, Hamilton, ON L8S 4K1, Canada (e-mail: chenjun@mcmaster.ca).}\thanks{Yi Liu is with the Department of Information Engineering, the Chinese University of Hong Kong, HKSAR, China (e-mail: ly023@ie.cuhk.edu.hk)} \\[1.5ex]
  {\normalsize\itshape Dedicated to the memory of Toby Berger}}
\maketitle

\begin{abstract}
Multiple description coding represents a source by several messages so that different subsets of the messages permit reconstruction at prescribed distortion levels. The Zhang--Berger region is the best-known single-letter achievable region for two-description coding; it extends the El Gamal--Cover region by incorporating a common description and is strictly larger in some cases. However, in all previously known cases where the Zhang--Berger region is tight, the El Gamal--Cover region is already tight. Moreover, whether the Zhang--Berger region is tight in general has remained open. In this paper, we give two complementary results for finite-alphabet sources with lossless central reconstruction. First, we establish a sufficient condition under which the Zhang--Berger region equals the operational rate region while the El Gamal--Cover region is strictly smaller. The condition combines a mixture of uniform rectangular source distributions with an incompatibility condition on marginally optimal list reconstructions. A six-symbol example admits exact characterizations of both regions; their minimum sum rates differ by approximately $0.061278$ bits per source symbol. Second, we establish a general criterion for strict suboptimality of the Zhang--Berger region. The criterion compares a global single-letter functional bound with an explicit two-letter perturbation whose mixture has exactly the required memoryless source marginal. 
For a ternary source and symmetric, integer-valued side distortion matrices, a rational two-letter construction improves upon the entire single-letter Zhang--Berger region by more than $\smallgap$ nats per source symbol. 
Thus the single-letter Zhang--Berger region can be
tight when the El Gamal--Cover region is not, but
it is not universally tight.
\end{abstract}


\section{Introduction}\label{sec:intro}
\IEEEPARstart{M}{ultiple} description coding asks how a source should be represented by several messages when the decoder may receive only a subset of them. In the two-description problem, each message must provide an acceptable reconstruction on its own, whereas the pair should provide a more accurate reconstruction. The encoder does not know which messages will be available. This requirement creates a tension between the information duplicated in the descriptions and the information conveyed only through their combination. The problem was studied in foundational work by Wolf, Wyner, and Ziv~\cite{WWZ}; a broad account of its operational motivation and coding techniques is given by Goyal~\cite{Goyal}.

El Gamal and Cover~\cite{EGC} obtained a general achievable rate-distortion region using correlated descriptions and a central refinement. Zhang and Berger~\cite{ZB} introduced a common description decoded by both side receivers. Their binary example showed that this additional layer can strictly enlarge the achievable region. We refer to these regions as the EGC and ZB regions, respectively. Wang, Chen, Zhao, Cuff, and Permuter~\cite{Wang} clarified the role of the refinement layer: the EGC region equals its antecedent EGC$^*$ form, and the two-description specialization of the Venkataramani--Kramer--Goyal region~\cite{VKG} equals the ZB region. 

Several important instances of the two-description problem have exact solutions. Ozarow~\cite{Ozarow} characterized the region for a memoryless Gaussian source under squared-error distortion. Ahlswede~\cite{Ahlswede} established optimality in the absence of excess sum rate. Fu and Yeung~\cite{FuYeung} proved tightness when one side decoder must recover a prescribed function of the source. In all these instances, the EGC region is already tight; adding the ZB common description does not enlarge the operational region. Zhang and Berger's later study of the no-excess-marginal-rate problem~\cite{ZB95} provides a different perspective: requiring each description to attain its own point-to-point rate-distortion limit severely constrains the side reconstructions, but does not in general determine their joint behavior. Further converse developments include the sum-rate bounds of Song, Shao, and Chen under symmetric distortion constraints~\cite{Song}.

For more than two descriptions, the structure of shared information is
richer, and additional coding mechanisms become available. Venkataramani,
Kramer, and Goyal~\cite{VKG} developed a general random-coding inner bound.
For the symmetric setting, Pradhan, Puri, and Ramchandran~\cite{PPR1}
introduced $(n,k)$ source--channel erasure codes, inspired by
maximum-distance-separable erasure codes. For a Gaussian source under
squared-error distortion, their construction allows any $k$ descriptions
to attain the point-to-point rate--distortion limit at their aggregate
rate, while additional descriptions further improve reconstruction
quality. Puri, Pradhan, and Ramchandran~\cite{PPR2} subsequently combined
these building blocks through a multilayer construction using random
binning, obtaining an achievable region for equal-rate descriptions with
distortion constraints that depend only on the number of descriptions
received. These constructions exploit the reconstructions available from
smaller subsets of descriptions as side information for decoding further
refinement information.

Tian and Chen~\cite{TianChen} developed further improvements for the
symmetric multiple-description problem using two additional ingredients:
systematic erasure coding applied to carefully selected source-coding
components, and quantization splitting. For the quadratic Gaussian source
with three descriptions, they exhibited achievable points outside the
Pradhan--Puri--Ramchandran region, including in the regime where every
pair of descriptions jointly attains the point-to-point rate--distortion
limit. Their constructions also illustrate that symmetric rate and
distortion constraints can benefit from time-sharing asymmetric
operating points. These ideas were incorporated into multilayer
constructions for a general number of descriptions.

Complementing these developments, combinatorial message
sharing~\cite{CMS} allows different common messages to be assigned to
different subsets of descriptions; the single common layer in the ZB
scheme is the two-description instance of this idea. Structured
constructions of Shirani and Pradhan~\cite{Shirani} give further
improvements in examples involving three or more descriptions. Together,
these results demonstrate the importance of subset-specific sharing,
binning, and algebraic structure when several descriptions are
available. Such improvements do not, by themselves, decide the
optimality of ZB for two descriptions. Before the results developed
here, ZB remained the standard best-known general single-letter inner
bound for that setting.

Two questions therefore deserve separate consideration. Can the ZB region be the entire rate-distortion region in an instance where the EGC region is strictly smaller? And is the ZB region always tight? To the best of our knowledge, the previously established exact characterizations cited above did not provide an affirmative answer to the first question, and the general optimality question remained unresolved. A strict inclusion between two inner bounds answers neither question: one still needs an operational converse in the first case, and an achievable point outside the larger inner bound in the second.

This paper gives an affirmative answer to the first question and a negative answer to the second, using finite-alphabet sources with a lossless central decoder. Our first result identifies a class of list-reconstruction problems in which each marginal rate-distortion lower bound can be attained simultaneously by ZB. The obstruction for EGC is explicit: the marginally optimal list distributions cannot be made conditionally independent given the source while also determining the source jointly. The resulting six-symbol example has a rectangular operational rate region. We determine its EGC region exactly, rather than only exclude one rate pair. We also exhibit an elementary two-letter EGC improvement, which illustrates how blocking begins to recover a benefit supplied immediately by the ZB common description.

Our second result uses a different feature of common descriptions. A binary common auxiliary can select between two dependent block distributions whose average is a product distribution. This preserves the memoryless source while changing the conditional information quantities that enter the ZB rate. We formulate a general sufficient condition for this change to improve upon \emph{all} single-letter ZB distributions, including those with arbitrary common auxiliaries. The single-letter comparison is global: it is not a comparison with a locally optimized test channel or with constant-common-message constructions alone. For an explicit ternary example, its verification is computer-assisted. The source probabilities, perturbation, and distortion matrices are exact rational data; interval arithmetic certifies the strict separation.

The comparison of a single-letter region with its block extensions has counterparts in channel coding. Nair, Xia, and Yazdanpanah~\cite{NXY} used a two-letter construction to establish suboptimality of the Han--Kobayashi region. Nair~\cite{Nair} formulated local and global tensorization questions for Marton's broadcast-channel region, and Huang, Liu, and Liu~\cite{HLL} recently established its suboptimality. Our analysis gives a source-coding version of this viewpoint. It also identifies an important distinction between one-letter second-order stability and the behavior of general two-letter perturbations.

The remainder of this paper is organized as follows. Section~\ref{sec:main} defines the model and states the two main theorems. Section~\ref{sec:proof1} proves the first theorem and gives the complete six-symbol analysis. Section~\ref{sec:proof2} proves the second theorem, develops its local interpretation, and verifies the ternary example. Section~\ref{sec:conclusion} concludes the paper. Appendix~\ref{app:certificate} specifies the finite certificate and the bounds used by its checker.

All alphabets are finite unless stated otherwise. Logarithms are natural, entropies and rates are in nats, and division by $\ln 2$ converts them to bits. We write $\hb(t)=-t\ln t-(1-t)\ln(1-t)$, with the usual continuous extensions at zero and one. Expectations and information quantities with a subscript are evaluated under that distribution. A superscript $n$ denotes an $n$-tuple. All decimal constants used to define an example or a certificate are exact; displayed decimal evaluations of entropies are explicitly identified as approximations or interval enclosures.

\section{Main Results}\label{sec:main}
Let $X_1,X_2,\ldots$ be independent with common distribution $p$ on a
finite alphabet $\X$. Let $\A$, $\B$, and $\mathcal X_0$ be
finite reproduction alphabets, and let
$d_1:\X\times\A\to[0,\infty)$,
$d_2:\X\times\B\to[0,\infty)$, and
$d_0:\X\times\mathcal X_0\to[0,\infty)$ be finite-valued
distortion measures. 

A blocklength-$n$ two-description code consists of encoding
maps $f_{j,n}:\X^n\to\mathcal M_{j,n}$, $j=1,2$, and decoding
maps
$g_{1,n}:\mathcal M_{1,n}\to\A^n$,
$g_{2,n}:\mathcal M_{2,n}\to\B^n$, and
$g_{0,n}:\mathcal M_{1,n}\times\mathcal M_{2,n}
\to\mathcal X_0^n$.
Writing $M_j=f_{j,n}(X^n)$, the reconstructions are
\begin{equation}\label{eq:code-reconstructions}
 \widehat A^n=g_{1,n}(M_1),\qquad
 \widehat B^n=g_{2,n}(M_2),\qquad
 \widehat X_0^n=g_{0,n}(M_1,M_2).
\end{equation}
A rate pair $(R_1,R_2)\in[0,\infty)^2$ is achievable at
distortion levels $(D_0,D_1,D_2)$ if there exists a sequence
of such codes satisfying
\begin{equation}\label{eq:oper-rates}
 \limsup_{n\to\infty}\frac1n\ln|\mathcal M_{j,n}|
 \le R_j,\qquad j=1,2,
\end{equation}
and
\begin{align}
 \limsup_{n\to\infty}\frac1n\sum_{t=1}^n
 \E d_0(X_t,\widehat X_{0,t})
 &\le D_0,\label{eq:oper0-general}\\
 \limsup_{n\to\infty}\frac1n\sum_{t=1}^n
 \E d_1(X_t,\widehat A_t)
 &\le D_1,\label{eq:oper1}\\
 \limsup_{n\to\infty}\frac1n\sum_{t=1}^n
 \E d_2(X_t,\widehat B_t)
 &\le D_2.\label{eq:oper2}
\end{align}
The set of all such rate pairs is denoted by
$\calR_\op(p,D_0,D_1,D_2)$.
The operational rate region is closed and convex.
The distortion measures and reproduction alphabets
are suppressed in the notation.

An equivalent refinement formulation of the
ZB region~\cite{ZB,Wang,EGK} is particularly convenient here.
Define $\calR_\ZB(p,D_0,D_1,D_2)$ to be the union of the
rate pairs satisfying
\begin{subequations}\label{eq:ZB-general}
\begin{align}
 R_1&\ge I(X;W,A),\label{eq:ZB-general1}\\
 R_2&\ge I(X;W,B),\label{eq:ZB-general2}\\
 R_1+R_2
 &\ge I(X;W)+I(X;W,A,B,C)\notag\\
 &\qquad{}+I(A;B\mid W),\label{eq:ZB-generalsum}
\end{align}
\end{subequations}
over joint distributions $P_{XWABC}$ with $P_X=p$,
$A\in\A$, $B\in\B$, and $C\in\mathcal X_0$, such that
\begin{equation}\label{eq:general-distortions}
 \begin{gathered}
 \E d_0(X,C)\le D_0,\\
 \E d_1(X,A)\le D_1,\qquad
 \E d_2(X,B)\le D_2.
 \end{gathered}
\end{equation}
Here $W$ represents information common to both descriptions,
$A$ and $B$ are the side reconstructions, and $C$ is the
central reconstruction. It suffices to restrict the common alphabet to
\begin{equation}\label{eq:ZB-general-cardinality}
 |\mathcal W|\le|\X|+6.
\end{equation}
No separate time-sharing variable is needed in the definition of
$\calR_\ZB(p,D_0,D_1,D_2)$, since any such variable can be absorbed
into the common auxiliary variable $W$.




For the EGC region, we make time sharing explicit.
Define $\calR_{\mathrm{EGC}}(p,D_0,D_1,D_2)$ to be the union
of the rate pairs satisfying
\begin{subequations}\label{eq:EGC-general}
\begin{align}
 R_1&\ge I(X;A\mid Q),\label{eq:EGC-general1}\\
 R_2&\ge I(X;B\mid Q),\label{eq:EGC-general2}\\
 R_1+R_2
 &\ge I(X;A,B,C\mid Q)
       +I(A;B\mid Q),\label{eq:EGC-generalsum}
\end{align}
\end{subequations}
over joint distributions of the form
\begin{equation}\label{eq:EGC-general-distribution}
 P_{QXABC}(q,x,a,b,c)
 =P_Q(q)p(x)P_{ABC\mid XQ}(a,b,c\mid x,q),
\end{equation}
subject to~\eqref{eq:general-distortions}.
It suffices to take
\begin{equation}\label{eq:EGC-general-cardinality}
 |\mathcal Q|\le6.
\end{equation}

The EGC region is the restriction of the ZB formulation to common
variables independent of $X$: setting $W=Q$
in~\eqref{eq:ZB-general} and using $I(X;Q)=0$
recovers~\eqref{eq:EGC-general}.
Suppressing the fixed arguments $(p,D_0,D_1,D_2)$, we have
\begin{equation}\label{eq:general-region-inclusions}
 \calR_{\mathrm{EGC}}
 \subseteq \calR_\ZB
 \subseteq \calR_\op.
\end{equation}

For the remainder of this paper, we focus on the special case
of lossless central reconstruction. Specifically, we set
$\mathcal X_0=\X$ and
\begin{equation}\label{eq:central-Hamming}
 d_0(x,c)=\one\{x\ne c\},\qquad D_0=0.
\end{equation}
The central requirement~\eqref{eq:oper0-general} then becomes
\begin{equation}\label{eq:oper0}
 \lim_{n\to\infty}\frac1n\sum_{t=1}^n
 \Pr\{X_t\ne\widehat X_{0,t}\}=0,
\end{equation}
while the side requirements remain
\eqref{eq:oper1} and~\eqref{eq:oper2}.
For this specialization, write
\begin{equation}\label{eq:lossless-region-notation}
 \calR_\star(p,D_1,D_2)
 :=
 \calR_\star(p,0,D_1,D_2),
 \qquad
 \star\in\{\op,\ZB,\mathrm{EGC}\}.
\end{equation}

Under~\eqref{eq:central-Hamming}, the single-letter central
distortion constraint forces $C=X$ almost surely.
Consequently, $\calR_\ZB(p,D_1,D_2)$ is the union of the
rate pairs satisfying
\begin{subequations}\label{eq:ZB}
\begin{align}
 R_1&\ge I(X;W,A),\label{eq:ZB1}\\
 R_2&\ge I(X;W,B),\label{eq:ZB2}\\
 R_1+R_2
 &\ge H(X)+I(X;W)+I(A;B\mid W),\label{eq:ZBsum}
\end{align}
\end{subequations}
over joint distributions $P_{XWAB}$ satisfying
\begin{equation}\label{eq:lossless-side-distortions}
 P_X=p,\qquad
 \E d_1(X,A)\le D_1,\qquad
 \E d_2(X,B)\le D_2.
\end{equation}
In this specialization, the common alphabet can be
restricted further to
\begin{equation}\label{eq:ZB-lossless-cardinality}
 |\mathcal W|\le|\X|+5.
\end{equation}
As in the general formulation, no external time sharing
is needed.


For reference, the EGC component associated with a joint
distribution $P_{XAB}$, without time sharing, has inequalities
\begin{equation}\label{eq:EGC}
 \begin{gathered}
 R_1\ge I(X;A),\qquad R_2\ge I(X;B),\\
 R_1+R_2\ge H(X)+I(A;B).
 \end{gathered}
\end{equation}
The full region $\calR_{\mathrm{EGC}}(p,D_1,D_2)$ includes
time sharing of these components in the joint rate and
side-distortion coordinates. Equivalently, it is the union
of the rate pairs satisfying
\begin{equation}\label{eq:EGC-lossless-timesharing}
 \begin{gathered}
 R_1\ge I(X;A\mid Q),\qquad
 R_2\ge I(X;B\mid Q),\\
 R_1+R_2\ge H(X)+I(A;B\mid Q),
 \end{gathered}
\end{equation}
over distributions
$P_{QXAB}=P_QpP_{AB\mid XQ}$ satisfying
\eqref{eq:lossless-side-distortions}. 
A sufficient cardinality bound is
\begin{equation}\label{eq:EGC-lossless-cardinality}
 |\mathcal Q|\le5.
\end{equation}
Thus taking $W$ constant in~\eqref{eq:ZB} gives an EGC
component, whereas allowing $W=Q$ independent of $X$
gives the full EGC region.

A useful identity for the lossless-central ZB formulation is
\begin{align}\label{eq:individualfit}
 &H(X)+I(X;W)+I(A;B\mid W)\notag\\
 &\quad-I(X;W,A)-I(X;W,B)\notag\\
 &=H(X\mid W,A,B)+I(A;B\mid X,W)\ge0.
\end{align}
Consequently, for a fixed test distribution, the sum-rate bound
in~\eqref{eq:ZBsum} is at least the sum of the two individual
rate bounds. The least sum rate permitted by that test distribution
is therefore exactly the right-hand side
of~\eqref{eq:ZBsum}.

For distortion pairs for which the region is nonempty,
define
\begin{equation}\label{eq:sumdef}
 S_\ZB(p,D_1,D_2)
 =
 \min_{(R_1,R_2)\in\calR_\ZB(p,D_1,D_2)}
 (R_1+R_2).
\end{equation}
Equivalently,
\begin{equation}\label{eq:sumdef-singleletter}
 S_\ZB(p,D_1,D_2)
 =
 H(X)+
 \min_{P_{XWAB}}
 \bigl\{I(X;W)+I(A;B\mid W)\bigr\},
\end{equation}
where the last minimum is over distributions satisfying
\eqref{eq:lossless-side-distortions}
and~\eqref{eq:ZB-lossless-cardinality}.
If the feasible set is empty, we set
$S_\ZB(p,D_1,D_2)=+\infty$.

\subsection{Tight ZB With a Strictly Smaller EGC Region}\label{subsec:main1}
Consider alphabets $\A,\B$ whose elements are subsets of $\X$, of sizes $k_1,k_2$, respectively, with
\begin{equation}\label{eq:listdist}
 d_1(x,a)=\one\{x\notin a\},\qquad
 d_2(x,b)=\one\{x\notin b\}.
\end{equation}
Assume $p(x)>0$ for every $x\in\X$. 
Writing $u=(u_a)_{a\in\A}$ and $v=(v_b)_{b\in\B}$,
define two sets of nonnegative vectors by
\begin{subequations}\label{eq:covers}
\begin{align}
 \Q_1(p)
 &=\left\{u\ge0:\ \sum_{a\ni x}u_a=k_1p(x),\
 x\in\X\right\},\label{eq:cover1}\\
 \Q_2(p)
 &=\left\{v\ge0:\ \sum_{b\ni x}v_b=k_2p(x),\
 x\in\X\right\}.\label{eq:cover2}
\end{align}
\end{subequations}
Recall that every $a\in\A$ contains exactly $k_1$ source
symbols, and every $b\in\B$ contains exactly $k_2$ source
symbols. Summing the constraints in~\eqref{eq:cover1}
over $x\in\X$ gives
\begin{align}\label{eq:cover-normalization}
 k_1
 &=k_1\sum_{x\in\X}p(x)\notag\\
 &=\sum_{x\in\X}\sum_{a\ni x}u_a\notag\\
 &=\sum_{a\in\A}|a|u_a
 =k_1\sum_{a\in\A}u_a.
\end{align}
Hence $\sum_{a\in\A}u_a=1$. The same argument gives
$\sum_{b\in\B}v_b=1$ for every $v\in\Q_2(p)$.
Thus the vectors in these sets are probability
distributions on the respective list alphabets.

To explain their operational significance, consider a
single-description reconstruction $A$ with zero list
distortion, so that $X\in A$ almost surely.
For every $a$ with $P_A(a)>0$, the conditional distribution of
$X$ given $A=a$ is supported on the $k_1$ elements of $a$.
Consequently,
\begin{equation}\label{eq:list-marginal-rate-bound}
 I(X;A)
 =H(X)-H(X\mid A)
 \ge H(X)-\ln k_1.
\end{equation}
Equality holds if and only if the source is conditionally
uniform on every list that occurs with positive
probability:
\begin{equation}\label{eq:list-uniform-posterior}
 P_{X\mid A}(x\mid a)
 =\frac{1}{k_1}\one\{x\in a\},
 \qquad P_A(a)>0.
\end{equation}

Writing $u_a=P_A(a)$, the source marginal under
\eqref{eq:list-uniform-posterior} satisfies
\begin{equation}\label{eq:cover-source-marginal}
 p(x)
 =\sum_{a\in\A}u_aP_{X\mid A}(x\mid a)
 =\frac{1}{k_1}\sum_{a\ni x}u_a,
 \qquad x\in\X.
\end{equation}
Thus $u\in\Q_1(p)$.
Conversely, every $u\in\Q_1(p)$ defines a joint distribution by
\begin{equation}\label{eq:cover-induced-joint-distribution}
 P_{XA}(x,a)
 =\frac{u_a}{k_1}\one\{x\in a\}.
\end{equation}
The constraints in~\eqref{eq:cover1} ensure that its
$X$-marginal is $p$, while $|a|=k_1$ ensures that its
$A$-marginal is $u$. This distribution has zero list distortion,
satisfies~\eqref{eq:list-uniform-posterior}, and therefore
attains equality in~\eqref{eq:list-marginal-rate-bound}.

It follows that, whenever $\Q_1(p)$ is nonempty, the
point-to-point zero-distortion rate is $H(X)-\ln k_1$,
and $\Q_1(p)$ is exactly the set of output distributions
of test channels attaining this rate.
The analogous statement holds for $\Q_2(p)$, with
zero-distortion rate $H(X)-\ln k_2$.


\begin{theorem}[Uniform grids and incompatible list distributions]\label{thm:tight}
Suppose there exist weights $\pi_w>0$, summing to one, and injective maps
\begin{equation}\label{eq:gridmap}
 f_w:\{1,\ldots,k_2\}\times\{1,\ldots,k_1\}\longrightarrow\X
\end{equation}
such that every row of $f_w$ belongs to $\A$, every column belongs to $\B$, and
\begin{equation}\label{eq:gridmix}
 p(x)=\sum_w\frac{\pi_w}{k_1k_2}\one\{x\in\operatorname{image}(f_w)\}.
\end{equation}
Put $r_j=H(p)-\ln k_j$, $j=1,2$.
Then at $(D_1,D_2)=(0,0)$,
\begin{equation}\label{eq:rectangle}
 \calR_\op=\calR_\ZB
 =\{(R_1,R_2):R_1\ge r_1,\ R_2\ge r_2\}.
\end{equation}
Moreover, the EGC region contains $(r_1,r_2)$ if and only if there exist $u\in\Q_1(p)$ and $v\in\Q_2(p)$ satisfying
\begin{equation}\label{eq:compatible}
 u_av_b=0\quad\text{whenever }|a\cap b|\ge2.
\end{equation}
In particular, if no such pair exists, the EGC region is strictly smaller than the ZB region and has a strictly larger minimum sum rate.
\end{theorem}

The grid condition provides an achievable common-description construction. Condition~\eqref{eq:compatible} is an exact obstruction for EGC at the marginally optimal corner. It involves only finite sets and linear feasibility once the supports of $u,v$ have been selected. A convenient sufficient test for incompatibility is a pair $(a_*,b_*)$ with $|a_*\cap b_*|\ge2$ for which every feasible $u,v$ has $u_{a_*}>0$ and $v_{b_*}>0$.

For an explicit example, write $ij=\{i,j\}$ and take
\begin{subequations}\label{eq:sixdata}
\begin{align}
 \X&=\{0,1,2,3,4,5\},\quad
 p=(1/4,1/4,1/8,1/8,1/8,1/8),\label{eq:sixp}\\
 \A&=\{01,23,04,15\},\qquad
 \B=\{02,13,01,45\}.\label{eq:sixlists}
\end{align}
\end{subequations}
The distortions are~\eqref{eq:listdist}. Define
\begin{equation}\label{eq:sixrs}
 r=\frac32\ln2,\qquad s=\frac{17}{4}\ln2-\frac34\ln3.
\end{equation}
Section~\ref{sec:proof1} proves the exact characterizations
\begin{subequations}\label{eq:sixregions}
\begin{align}
 &\calR_\op=\calR_\ZB=\{(R_1,R_2):R_1,R_2\ge r\},\label{eq:sixzb}\\
 &\calR_\EGC=\{(R_1,R_2):R_1,R_2\ge r,\ R_1+R_2\ge s\}.\label{eq:sixegc}
\end{align}
\end{subequations}
The minimum-sum-rate gap in bits is
\begin{equation}\label{eq:sixgap}
 \frac{s-2r}{\ln2}=\frac54-\frac34\log_2 3
 =0.061278124459\ldots.
\end{equation}

\subsection{A Criterion for Strict Suboptimality of ZB}\label{subsec:main2}
The next result applies to arbitrary finite side reconstruction alphabets and arbitrary nonnegative distortions. Let $\alpha,\beta\ge0$, let $\lambda:\X\to\R$, and set
\begin{align}
 c(x,a,b)&=\alpha d_1(x,a)+\beta d_2(x,b)-\lambda(x),\label{eq:cost}\\
 \F_c(P)&=I_P(A;B)-H_P(X)+\E_P c(X,A,B).\label{eq:functional}
\end{align}
Unlike the test distributions in~\eqref{eq:ZB}, the argument $P$ in~\eqref{eq:functional} is allowed to have \emph{any} source marginal.

Let $q$ be a reference distribution of $Z=(X,A,B)$ with $q_X=p$. A real symmetric function $h$ on $\supp(q)^2$ is called centered in both coordinates if
\begin{equation}\label{eq:center}
 \sum_{z'}q(z')h(z,z')=0\quad\text{for every }z\in\supp(q).
\end{equation}
Symmetry gives the analogous column identities. For $\varepsilon>0$ satisfying $\varepsilon\norm h_\infty<1$, define
\begin{equation}\label{eq:pm}
 P_\pm(z_1,z_2)=q(z_1)q(z_2)[1\pm\varepsilon h(z_1,z_2)].
\end{equation}
Put $Y=(A,B)$ and define
\begin{align}\label{eq:Delta}
 \Delta_\varepsilon=\frac14\sum_{\sigma\in\{+,-\}}\big[&I_{P_\sigma}(Y_1;Y_2)+I_{P_\sigma}(X_1;X_2)\notag\\
 &-I_{P_\sigma}(A_1;A_2)-I_{P_\sigma}(B_1;B_2)\big].
\end{align}

Introduce a common auxiliary variable $W\in\{+,-\}$ through
the joint distribution
\begin{equation}\label{eq:two-letter-joint-distribution}
 P_{WZ_1Z_2}(\sigma,z_1,z_2)
 =\frac12P_\sigma(z_1,z_2),
 \qquad \sigma\in\{+,-\}.
\end{equation}
Since $(P_++P_-)/2=q\otimes q$, the unconditional source
distribution is $P_{X_1X_2}=p\otimes p$.
The centering condition preserves the marginal distribution of
each coordinate separately. Indeed, for every
$z_1\in\supp(q)$,
\begin{align}\label{eq:pm-first-marginal}
 P_{\pm,Z_1}(z_1)
 &=\sum_{z_2\in\supp(q)}P_\pm(z_1,z_2)\notag\\
 &=q(z_1)\left[
 1\pm\varepsilon
 \sum_{z_2\in\supp(q)}q(z_2)h(z_1,z_2)
 \right]\notag\\
 &=q(z_1),
\end{align}
where the last equality follows
from~\eqref{eq:center}.
Similarly, symmetry of $h$ gives
\begin{align}\label{eq:pm-column-centering}
 \sum_{z_1\in\supp(q)}q(z_1)h(z_1,z_2)
 &=\sum_{z_1\in\supp(q)}q(z_1)h(z_2,z_1)\notag\\
 &=0,
\end{align}
and hence
\begin{equation}\label{eq:pm-second-marginal}
 P_{\pm,Z_2}(z_2)
 =\sum_{z_1\in\supp(q)}P_\pm(z_1,z_2)
 =q(z_2).
\end{equation}
Both marginals also vanish outside $\supp(q)$.
Thus, under either conditional distribution $P_\sigma$, each
triple $(X_i,A_i,B_i)$ has exactly the reference distribution $q$.

Since each side distortion depends only on variables
within a single coordinate, it follows that, for
$i=1,2$ and $\sigma\in\{+,-\}$,
\begin{align}
 \E_{P_\sigma}d_1(X_i,A_i)
 &=\sum_{x,a,b}q(x,a,b)d_1(x,a)\notag\\
 &=\E_q d_1(X,A),\label{eq:pm-first-side-distortion}\\
 \E_{P_\sigma}d_2(X_i,B_i)
 &=\sum_{x,a,b}q(x,a,b)d_2(x,b)\notag\\
 &=\E_q d_2(X,B).\label{eq:pm-second-side-distortion}
\end{align}
Consequently, the normalized two-letter distortions
satisfy
\begin{align}
 \frac12\sum_{i=1}^2\E_{P_\sigma}d_1(X_i,A_i)
 &=\E_q d_1(X,A),\label{eq:pm-normalized-distortion1}\\
 \frac12\sum_{i=1}^2\E_{P_\sigma}d_2(X_i,B_i)
 &=\E_q d_2(X,B).\label{eq:pm-normalized-distortion2}
\end{align}
These equalities hold for each value of $\sigma$ and
therefore also after averaging over $W$.
The coordinates need not be independent under
$P_\sigma$: the perturbation changes their dependence
while preserving their individual distributions and the
resulting per-symbol side distortions.


Write $X^2=(X_1,X_2)$, $A^2=(A_1,A_2)$, and
$B^2=(B_1,B_2)$. For the test distribution~\eqref{eq:two-letter-joint-distribution}, the least
sum rate per original source symbol achievable by applying
the lossless-central ZB construction to $X^2$ is
\begin{equation}\label{eq:S2-definition}
 S_2(q,h,\varepsilon)
 :=\frac12\bigl[
 H(X^2)+I(X^2;W)+I(A^2;B^2\mid W)\bigr].
\end{equation}
We abbreviate it as $S_2$ when
the dependence on $(q,h,\varepsilon)$ is clear.

\begin{theorem}[A two-letter improvement criterion]\label{thm:nontight}
Suppose, for some $K\in\R$, that
\begin{equation}\label{eq:globalhyp}
 \F_c(P)\ge K\qquad\text{for every distribution }P\text{ on }\X\times\A\times\B.
\end{equation}
For a reference distribution $q$ and centered perturbation $h$ as above, let
\begin{equation}\label{eq:eta}
 \begin{gathered}
 D_1=\E_q d_1(X,A),\qquad D_2=\E_q d_2(X,B),\\
 \eta=\F_c(q)-K.
 \end{gathered}
\end{equation}
If
\begin{equation}\label{eq:strictcriterion}
 \eta+\Delta_\varepsilon<0,
\end{equation}
then the ZB region is strictly suboptimal at $(p,D_1,D_2)$. The two-letter construction
in~\eqref{eq:two-letter-joint-distribution} achieves the normalized
sum rate
\begin{equation}\label{eq:twoexact}
 S_2(q,h,\varepsilon)
 =H(p)+I_q(A;B)+\Delta_\varepsilon,
\end{equation}
whereas
\begin{equation}\label{eq:globallower}
 S_\ZB(p,D_1,D_2)\ge H(p)+I_q(A;B)-\eta.
\end{equation}
Thus the certified separation is at least $-\eta-\Delta_\varepsilon>0$.
\end{theorem}

The condition is finite-dimensional and uses ordinary information quantities. Its local form provides a useful analytical test. For a function $V$ of $Z$, let $q_V$ denote its distribution
under $q$ and define, for $v_1,v_2\in\supp(q_V)$,
\begin{equation}\label{eq:hVdef}
 h_V(v_1,v_2)
 =\E_{q\otimes q}\bigl[
 h(Z_1,Z_2)\mid V_1=v_1,V_2=v_2
 \bigr].
\end{equation}
We use the weighted $L^2$ norm
\begin{align}\label{eq:hVnorm}
 \norm{h_V}_2^2
 &:=\sum_{v_1,v_2\in\supp(q_V)}
 q_V(v_1)q_V(v_2)h_V(v_1,v_2)^2\notag\\
 &=\E_{q\otimes q}\bigl[h_V(V_1,V_2)^2\bigr].
\end{align}
Define
\begin{equation}\label{eq:kappa}
 \kappa(h)
 =\norm{h_Y}_2^2+\norm{h_X}_2^2
  -\norm{h_A}_2^2-\norm{h_B}_2^2,
\end{equation}
where each norm uses the marginal distribution corresponding to
its subscript.
We will prove
\begin{equation}\label{eq:Deltaexp}
\Delta_\varepsilon=\frac{\varepsilon^2}{4}\kappa(h)+O(\varepsilon^4).
\end{equation}
In particular, if $\F_c(q)=K$ and $\kappa(h)<0$, then every sufficiently small positive $\varepsilon$ satisfies~\eqref{eq:strictcriterion}. For an approximate minimizer, the positive quantity $\eta$ must be overcome by a \emph{finite} perturbation; a negative quadratic coefficient alone is insufficient. Section~\ref{subsec:local} supplies both the exact formula and a remainder bound.

Here is the ternary instance used in this paper:
\begin{subequations}\label{eq:ternarydata}
\begin{align}
 p&=(3/8,1/2,1/8),\qquad \X=\A=\B=\{0,1,2\},\label{eq:ternaryp}\\
 d_1&=\begin{pmatrix}1&1&6\\1&3&0\\6&0&6\end{pmatrix},\qquad
 d_2=\begin{pmatrix}2&3&6\\3&1&0\\6&0&6\end{pmatrix},\label{eq:ternaryd}\\
 D_1&=317/500,\qquad D_2=247/200.\label{eq:ternarytargets}
\end{align}
\end{subequations}
Rows index $x$ and columns index the side
reconstruction.
The exact data and certificate in Section~\ref{subsec:ternary} give
\begin{subequations}\label{eq:ternaryseparation}
\begin{align}
 S_\ZB&\ge0.99436579573869896912,\label{eq:ternarylower}\\
 S_2&\le0.99436456864635033320.\label{eq:ternaryupper}
\end{align}
\end{subequations}
The difference exceeds $\smallgap$ nats per source symbol. 

\section{Proof of Theorem~\ref{thm:tight} and the Six-Symbol Example}\label{sec:proof1}
\subsection{The Operational Converse and the Grid Construction}
Let $L$ be a list of size $k$ and put $e=\Pr\{X\notin L\}$. The error indicator $E=\one\{X\notin L\}$ is a function of $(X,L)$. The entropy chain rule, conditioning on $E$, gives
\begin{align}\label{eq:listentropy}
 H(X\mid L)&=H(E\mid L)+H(X\mid E,L)\notag\\
 &\le\hb(e)+(1-e)\ln k+e\ln|\X|\notag\\
 &\le\ln k+\hb(e)+e\ln|\X|.
\end{align}
This deliberately simple bound also covers $k=|\X|$. If a length-$n$ code produces lists $L_t$ from a message $M$, let $e_t=\Pr\{X_t\notin L_t\}$ and $\bar e=n^{-1}\sum_t e_t$. Since $L^n$ is determined by $M$,
\begin{align}\label{eq:listblockconverse}
 \ln|\mathcal M|&\ge H(M)\notag\\&\ge I(X^n;M)\notag\\
 &\ge I(X^n;L^n)\notag\\
 &=nH(p)-H(X^n\mid L^n)\notag\\
 &\ge nH(p)-\sum_{t=1}^n H(X_t\mid L_t)\notag\\
 &\ge n[H(p)-\ln k-\hb(\bar e)-\bar e\ln|\X|].
\end{align}
The last step uses~\eqref{eq:listentropy} and concavity of $\hb$. Letting $\bar e\to0$ in the marginal
converse~\eqref{eq:listblockconverse} yields
\begin{equation}\label{eq:rectangle-converse}
 \calR_\op(p,0,0)
 \subseteq
 \{(R_1,R_2):R_1\ge r_1,\ R_2\ge r_2\}.
\end{equation}

To attain this outer bound, draw $W$ with distribution $\pi$.
Conditional on $W=w$, draw a row index
$I\in\{1,\ldots,k_2\}$ and a column index
$J\in\{1,\ldots,k_1\}$ independently and uniformly, and set
\begin{equation}\label{eq:griddistribution}
 \begin{aligned}
 X&=f_W(I,J),\\
 A&=\{f_W(I,j):1\le j\le k_1\},\\
 B&=\{f_W(i,J):1\le i\le k_2\}.
 \end{aligned}
\end{equation}
Equation~\eqref{eq:gridmix} gives the desired source
marginal $p$. Moreover, $X\in A\cap B$ almost surely,
so both side distortion constraints are satisfied:
\begin{equation}\label{eq:grid-side-distortions}
 \E d_1(X,A)=\E d_2(X,B)=0.
\end{equation}
The injectivity of $f_w$, together with the independent
uniform choice of $I$ and $J$, gives
\begin{subequations}\label{eq:gridentropies}
\begin{align}
 H(X\mid W)&=\ln(k_1k_2),&
 I(A;B\mid W)&=0,\label{eq:grident1}\\
 H(X\mid W,A)&=\ln k_1,&
 H(X\mid W,B)&=\ln k_2.\label{eq:grident2}
\end{align}
\end{subequations}
The right-hand sides of~\eqref{eq:ZB1}
and~\eqref{eq:ZB2} are therefore $r_1$ and $r_2$,
respectively, while the right-hand side
of~\eqref{eq:ZBsum} is
\begin{equation}\label{eq:gridsum}
 H(p)+I(X;W)+I(A;B\mid W)=2H(p)-\ln(k_1k_2)=r_1+r_2.
\end{equation}
Thus all three rate inequalities in~\eqref{eq:ZB}
hold at $(r_1,r_2)$. 
The lossless-central ZB bound, together
with~\eqref{eq:grid-side-distortions}, therefore yields
$(r_1,r_2)\in\calR_\ZB(p,0,0)$.
Since $\calR_\ZB$ is upward closed and contained in
$\calR_\op$, the converse inclusion
in~\eqref{eq:rectangle-converse} completes the proof
of~\eqref{eq:rectangle}.



\subsection{An Exact Compatibility Condition for EGC}
Consider any test distribution $P_{XAB}$ with $P_X=p$ and zero
side distortions. Then $X\in A\cap B$ almost surely.
Define the nonnegative entropy deficits
\begin{equation}\label{eq:deficits}
 \delta_A=\ln k_1-H(X\mid A),\qquad
 \delta_B=\ln k_2-H(X\mid B).
\end{equation}
Applying~\eqref{eq:individualfit} with $W$ constant
and using~\eqref{eq:deficits} yields
\begin{align}\label{eq:cornerdecomp}
 &H(p)+I(A;B)-(r_1+r_2)\notag\\
 &\qquad=\delta_A+\delta_B
          +I(A;B\mid X)+H(X\mid A,B).
\end{align}
Each term on the right is nonnegative. Consequently,
the EGC component corresponding to this test distribution
contains $(r_1,r_2)$ if and only if all four terms vanish.

Equality $\delta_A=0$ holds precisely when $X\mid A=a$ is uniform on the whole list $a$ for each positive-probability $a$. If $u_a=P_A(a)$, this says
\begin{equation}\label{eq:uniformbackward}
 \begin{aligned}
 P_{XA}(x,a)&=\frac{u_a}{k_1}\one\{x\in a\},\\
 P_{A\mid X}(a\mid x)&=\frac{u_a}{k_1p(x)}\one\{x\in a\}.
 \end{aligned}
\end{equation}
Summing the first expression over $a$ gives exactly~\eqref{eq:cover1}. Conversely, every $u\in\Q_1(p)$ defines a valid channel through the second expression. The same statements hold for $v\in\Q_2(p)$ and $B$.

If, in addition, $I(A;B\mid X)=0$, the joint distribution is forced to be
\begin{equation}\label{eq:jointcovers}
 P_{XAB}(x,a,b)=\frac{u_av_b}{k_1k_2p(x)}\one\{x\in a\cap b\}.
\end{equation}
For an active pair $(a,b)$, every element of $a\cap b$ has positive mass in~\eqref{eq:jointcovers}. Hence $H(X\mid A,B)=0$ if and only if each active intersection contains at most one element, which is~\eqref{eq:compatible}. 
Conversely, if $u,v$ satisfy~\eqref{eq:compatible}, use their channels in~\eqref{eq:uniformbackward} independently given $X$. This constructs~\eqref{eq:jointcovers}, makes all four terms in~\eqref{eq:cornerdecomp} zero, and attains the corner in EGC.

It remains to address time sharing. The set of distributions
$P_{XAB}$ with $P_X=p$ and zero side distortions is
compact. If no compatible $u,v$ exist, the preceding
characterization shows that the right-hand side
of~\eqref{eq:cornerdecomp} is strictly positive at every
distribution in this set. By continuity and compactness, its
minimum is some $\gamma>0$.
For any EGC time-sharing representation with zero
averaged side distortions, nonnegativity of the
distortion measures forces every positive-weight branch
to have zero side distortions. Since the time-sharing
variable $Q$ is independent of $X$, each such branch
also has source marginal $p$. Applying the same bound
to every branch therefore gives
\begin{align}\label{eq:egc-sum-gap}
 R_1+R_2
 &\ge H(p)+I(A;B\mid Q)\notag\\
 &\ge r_1+r_2+\gamma.
\end{align}
Thus the EGC region excludes $(r_1,r_2)$ and has a
strictly larger minimum sum rate than the ZB region.
This completes the proof of Theorem~\ref{thm:tight}.


\subsection{The Six-Symbol Operational Region}
Table~\ref{tab:six} lists all allowed zero-cost outputs for~\eqref{eq:sixdata}.
\begin{table}[t]
\caption{The six-symbol source and its zero-cost lists. All other outputs in the corresponding alphabet have cost one.}\label{tab:six}
\centering
\begin{tabular}{cccc}\toprule
$x$&$p(x)$&Allowed $A$&Allowed $B$\\\midrule
0&$1/4$&$01,04$&$02,01$\\
1&$1/4$&$01,15$&$13,01$\\
2&$1/8$&$23$&$02$\\
3&$1/8$&$23$&$13$\\
4&$1/8$&$04$&$45$\\
5&$1/8$&$15$&$45$\\\bottomrule
\end{tabular}
\end{table}
The two grids, each used with probability $1/2$, are
\begin{equation}\label{eq:sixgrids}
 f_0=\begin{pmatrix}0&1\\2&3\end{pmatrix},\qquad
 f_1=\begin{pmatrix}0&4\\1&5\end{pmatrix}.
\end{equation}
Their row and column lists are those in~\eqref{eq:sixlists}, and their mixture is~\eqref{eq:sixp}. Since
\begin{equation}\label{eq:sixentropy}
 H(p)=2\left(-\frac14\ln\frac14\right)+4\left(-\frac18\ln\frac18\right)=\frac52\ln2,
\end{equation}
Theorem~\ref{thm:tight} gives~\eqref{eq:sixzb}.

We next verify that both cover sets in~\eqref{eq:covers}
are singletons. Here $k_1=k_2=2$, so the right-hand side
of each cover equation is $2p(x)$, which equals $1/2$
for $x=0,1$ and $1/4$ for $x=2,3,4,5$.
For the first receiver, the admissible lists are
$01,23,04,15$. Symbols $2$ and $3$ occur only in $23$,
symbol $4$ occurs only in $04$, and symbol $5$ occurs
only in $15$. The corresponding cover equations give
\begin{equation}\label{eq:six-cover-A-forced}
 u_{23}=u_{04}=u_{15}=\frac14.
\end{equation}
The equations at $x=0$ and $x=1$ are
\begin{equation}\label{eq:six-cover-A-remaining}
 u_{01}+u_{04}=\frac12,\qquad
 u_{01}+u_{15}=\frac12,
\end{equation}
so $u_{01}=1/4$. These values satisfy every cover
equation, and hence the uniform distribution on $\A$
is the unique element of $\Q_1(p)$.
For the second receiver, the admissible lists are
$02,13,01,45$. Symbol $2$ occurs only in $02$, symbol
$3$ occurs only in $13$, and symbols $4$ and $5$ occur
only in $45$. Thus
\begin{equation}\label{eq:six-cover-B-forced}
 v_{02}=v_{13}=v_{45}=\frac14.
\end{equation}
The remaining equations are
\begin{equation}\label{eq:six-cover-B-remaining}
 v_{02}+v_{01}=\frac12,\qquad
 v_{13}+v_{01}=\frac12,
\end{equation}
which force $v_{01}=1/4$. Therefore the uniform
distribution on $\B$ is the unique element of
$\Q_2(p)$.
The marginally optimal output distributions at the two receivers
each assign probability $1/4$ to the list $01$.
Consequently,
\begin{equation}\label{eq:six-cover-incompatibility}
 u_{01}v_{01}=\frac1{16}>0,
 \qquad |01\cap01|=2.
\end{equation}
This violates~\eqref{eq:compatible}. Since the cover
distributions are unique, no alternative pair can avoid this
conflict. Theorem~\ref{thm:tight} therefore shows that
the EGC region excludes the operational corner
$(\tfrac32\ln2,\tfrac32\ln2)$ and has minimum sum rate
strictly greater than $3\ln2$, whereas the ZB region
attains this value.


At the ZB corner $(\tfrac32\ln2,\tfrac32\ln2)$, each description operates at its
point-to-point rate--distortion limit. To see this,
recall that $R_{d_1}(0)$ is the minimum of $I(X;A)$
over test channels with source marginal $p$ and zero
side distortion. Such a test channel satisfies
$X\in A$ almost surely. Since every admissible list
contains two symbols, $H(X\mid A)\le\ln2$, and hence
\begin{equation}\label{eq:six-marginal-lower}
 I(X;A)\ge H(p)-\ln2=\frac32\ln2.
\end{equation}
The same argument applies to the second receiver.
The cover distributions obtained above attain these lower
bounds. Indeed, their associated marginal test
channels make $X$ conditionally uniform on each
reported list, giving
\begin{equation}\label{eq:six-marginal-entropies}
 H(X\mid A)=H(X\mid B)=\ln2.
\end{equation}
Consequently,
\begin{equation}\label{eq:six-marginal-RD}
 R_{d_1}(0)=R_{d_2}(0)
 =H(p)-\ln2=\frac32\ln2.
\end{equation}
The sum rate at the ZB corner, however, exceeds the
central lossless limit $H(p)$ by
\begin{equation}\label{eq:excesssum}
 3\ln2-\frac52\ln2=\frac12\ln2>0.
\end{equation}
Thus this is a no-excess-marginal-rate example, not a no-excess-sum-rate example. Also, zero list distortion does not prescribe a fixed function of the source. At $x=0$, for example, both $01$ and $04$ are acceptable outputs at decoder~1. Replacing this set-valued requirement by a prescribed selector would change the problem. This is why the example is not covered by the exact-function result of Fu and Yeung~\cite{FuYeung}.

\subsection{The Exact EGC Region}
We next prove the sum-rate lower bound needed
for~\eqref{eq:sixegc}. Consider an arbitrary test distribution
$P_{XAB}$ with $P_X=p$ and zero side distortions.
Thus $X\in A\cap B$ almost surely. We allow all such
test distributions, including those that do not attain the
marginal rate--distortion limits.

Write the second-side output probabilities as
\begin{equation}\label{eq:bweights}
 \begin{aligned}
 b_0&=P_B(02),& b_1&=P_B(13),\\
 b_2&=P_B(01),& b_3&=P_B(45).
 \end{aligned}
\end{equation}
Zero side distortion constrains these probabilities.
When $X=4$ or $X=5$, the only admissible second-side
output is $45$; conversely, this list cannot be
reported for any other source symbol. Hence
$b_3=p(4)+p(5)=1/4$.
Similarly, $X=2$ forces the output $02$, and $X=3$
forces the output $13$, giving
$b_0\ge p(2)=1/8$ and $b_1\ge p(3)=1/8$.
Together with normalization, these observations yield
\begin{equation}\label{eq:bconstraints}
 \begin{gathered}
 b_3=\frac14,\qquad b_0,b_1\ge\frac18,\\
 b_0+b_1+b_2=\frac34.
 \end{gathered}
\end{equation}

To lower-bound $I(A;B)$, we construct a family of
comparison distributions on $\B$, indexed by the
first-side list $a$. For the given marginal $P_B$,
define positive source weights
\begin{equation}\label{eq:rweights}
 (t_0,t_1,t_2,t_3,t_4,t_5)
 =
 \left(
 1,1,\frac{3}{8b_0},\frac{3}{8b_1},4b_1,4b_0
 \right).
\end{equation}
These weights are well defined and strictly positive
because $b_0,b_1\ge1/8$.
For each pair of lists, set
\begin{equation}\label{eq:gdefinition}
 g(a,b)=
 \begin{cases}
 \displaystyle\max_{x\in a\cap b}t_x,
     &a\cap b\ne\varnothing,\\
 0,&a\cap b=\varnothing.
 \end{cases}
\end{equation}
This definition ensures that $g(a,b)$ is at least
$t_x$ for every source symbol compatible with the
pair $(a,b)$.

The intersections of the admissible lists give the
following values:
\begin{equation}\label{eq:gtable}
 \begin{array}{c|cccc}
 g(a,b)&02&13&01&45\\ \hline
 01&1&1&1&0\\
 23&\dfrac{3}{8b_0}&\dfrac{3}{8b_1}&0&0\\
 04&1&0&1&4b_1\\
 15&0&1&1&4b_0
 \end{array}
\end{equation}
For example, $04\cap45=\{4\}$ gives
$g(04,45)=t_4=4b_1$, whereas $23\cap01=\varnothing$
gives $g(23,01)=0$.

The weights in~\eqref{eq:rweights} are chosen so that
all four weighted row sums
$s_a:=\sum_{b\in\B}P_B(b)g(a,b)$ have the same value.
Indeed, using~\eqref{eq:bconstraints},
\begin{equation}\label{eq:grows}
 \begin{aligned}
 s_{01}
 &=b_0+b_1+b_2=\frac34,\\
 s_{23}
 &=b_0\frac{3}{8b_0}+b_1\frac{3}{8b_1}
   =\frac34,\\
 s_{04}
 &=b_0+b_2+4b_1b_3
   =b_0+b_1+b_2=\frac34,\\
 s_{15}
 &=b_1+b_2+4b_0b_3
   =b_0+b_1+b_2=\frac34.
 \end{aligned}
\end{equation}
We may therefore define, for every $a\in\A$,
\begin{equation}\label{eq:comparison-distribution}
 Q_a(b):=\frac{P_B(b)g(a,b)}{s_a}
        =\frac43P_B(b)g(a,b),
 \qquad b\in\B.
\end{equation}
Each $Q_a$ is nonnegative and sums to one by
\eqref{eq:grows}.

If $P_{AB}(a,b)>0$, then $P_B(b)>0$ and
$a\cap b\ne\varnothing$, because $X\in A\cap B$
almost surely. Positivity of the source weights
therefore gives $g(a,b)>0$ and $Q_a(b)>0$.
Thus, for every $a$ with $P_A(a)>0$, the support of
$P_{B\mid A=a}$ is contained in that of $Q_a$,
and the following relative entropies are finite.
Nonnegativity of relative entropy gives
\begin{align}\label{eq:egcdual}
 0
 &\le
 \sum_{a:P_A(a)>0}P_A(a)
 \KL(P_{B\mid A=a}\Vert Q_a)\notag\\
 &=
 \sum_{\substack{a,b:\\P_{AB}(a,b)>0}}
 P_{AB}(a,b)
 \ln\frac{P_{AB}(a,b)}{P_A(a)Q_a(b)}\notag\\
 &=
 \sum_{\substack{a,b:\\P_{AB}(a,b)>0}}
 P_{AB}(a,b)
 \ln\frac{P_{AB}(a,b)}{P_A(a)P_B(b)}\notag\\
 &\qquad{}-\E\ln g(A,B)-\ln(4/3)\notag\\
 &=I(A;B)-\E\ln g(A,B)+\ln(3/4).
\end{align}

Since $X\in A\cap B$ almost surely,
\eqref{eq:gdefinition} implies $g(A,B)\ge t_X$.
Monotonicity of the logarithm then gives
$\E\ln g(A,B)\ge\E\ln t_X$.
The latter expectation depends only on the source
marginal and the chosen weights. In particular,
$t_0=t_1=1$ and $p(x)=1/8$ for $x=2,3,4,5$, so
\begin{equation}\label{eq:source-weight-average}
 \E\ln t_X
 =\frac18\sum_{x=2}^5\ln t_x
 =\frac18\ln(t_2t_3t_4t_5).
\end{equation}
The dependence on the unknown output probabilities
cancels in this product:
\begin{equation}\label{eq:source-weight-product}
 t_2t_3t_4t_5
 =
 \frac{3}{8b_0}\frac{3}{8b_1}(4b_1)(4b_0)
 =\frac94.
\end{equation}
Combining~\eqref{eq:egcdual}--%
\eqref{eq:source-weight-product} therefore yields
\begin{align}\label{eq:Iabexactlower}
 I(A;B)
 &\ge \E\ln t_X-\ln(3/4)\notag\\
 &=\frac18\ln(9/4)-\ln(3/4)\notag\\
 &=\frac74\ln2-\frac34\ln3.
\end{align}
Although the comparison distributions depend on $P_B$,
the resulting lower bound is the same for every
zero-side-distortion test distribution with source marginal $p$.

This uniform bound also applies when time sharing is
allowed. Let $Q$ be the EGC time-sharing variable.
Because the averaged side distortions are zero and
the distortion measures are nonnegative, every branch
with $P_Q(q)>0$ has zero side distortions.
Furthermore, $Q$ is independent of $X$, so every such
branch has source marginal $p$.
Applying~\eqref{eq:Iabexactlower} separately to each
branch and averaging gives
\begin{equation}\label{eq:Iab-timesharing-lower}
 I(A;B\mid Q)
 \ge \frac74\ln2-\frac34\ln3.
\end{equation}
The EGC sum-rate constraint and~\eqref{eq:sixentropy}
therefore imply
\begin{align}\label{eq:sixegc-sum-converse}
 R_1+R_2
 &\ge H(p)+I(A;B\mid Q)\notag\\
 &\ge \frac52\ln2+\frac74\ln2-\frac34\ln3\notag\\
 &=\frac{17}{4}\ln2-\frac34\ln3=s.
\end{align}
Together with the marginal rate lower bounds, this
establishes the converse inclusion
in~\eqref{eq:sixegc}.

We now show that the sum-rate lower bound is attainable
and determine the entire EGC region. Define the
conditional distribution by
\begin{equation}\label{eq:sixendpointdistribution}
 \begin{aligned}
 P_{AB\mid X}(04,02\mid0)
 &=P_{AB\mid X}(04,01\mid0)=\frac12,\\
 P_{AB\mid X}(15,13\mid1)
 &=P_{AB\mid X}(15,01\mid1)=\frac12,\\
 P_{AB\mid X}(23,02\mid2)
 &=P_{AB\mid X}(23,13\mid3)=1,\\
 P_{AB\mid X}(04,45\mid4)
 &=P_{AB\mid X}(15,45\mid5)=1,
 \end{aligned}
\end{equation}
with all other conditional probabilities equal to zero.
Thus $A$ is determined by $X$, while $B$ is randomized
only when $X=0$ or $X=1$.
Every outcome satisfies $X\in A\cap B$, so both side
distortions are zero.

Since $p(0)=p(1)=1/4$, splitting either of these source
probabilities equally gives two joint outcomes of
probability $1/8$. Each of the remaining four source
symbols has probability $1/8$ and produces a
deterministic output pair. The complete joint support
is therefore
\begin{equation}\label{eq:endpoint-joint-distribution}
 \begin{array}{c|cc|c}
 x&a&b&P_{XAB}(x,a,b)\\ \hline
 0&04&02&1/8\\
 0&04&01&1/8\\
 1&15&13&1/8\\
 1&15&01&1/8\\
 2&23&02&1/8\\
 3&23&13&1/8\\
 4&04&45&1/8\\
 5&15&45&1/8
 \end{array}
\end{equation}
The eight output pairs $(a,b)$ in this table are
distinct. Hence $(A,B)$ is uniform on eight pairs.

Counting the occurrences of each side output gives
\begin{equation}\label{eq:endpoint-marginals}
 \begin{gathered}
 P_A(23)=\frac14,\qquad
 P_A(04)=P_A(15)=\frac38,\qquad P_A(01)=0,\\
 P_B(02)=P_B(13)=P_B(01)=P_B(45)=\frac14.
 \end{gathered}
\end{equation}
Consequently,
\begin{subequations}\label{eq:endpointentropies}
\begin{align}
 H(A)
 &=-\frac14\ln\frac14
   -2\left(\frac38\ln\frac38\right)=s-r,\label{eq:HAendpoint}\\
 H(B)&=2\ln2,\qquad
 H(A,B)=3\ln2,\label{eq:HBendpoint}\\
 I(A;B)
 &=\frac74\ln2-\frac34\ln3.
 \label{eq:IABendpoint}
\end{align}
\end{subequations}

The deterministic dependence of $A$ on $X$ gives
$H(A\mid X)=0$.
For $X=0,1$, the two possible values of $B$ are
equiprobable, giving conditional entropy $\ln2$;
for every other source symbol, $B$ is deterministic.
Therefore
\begin{equation}\label{eq:endpoint-conditional-entropy}
 H(B\mid X)
 =[p(0)+p(1)]\ln2
 =\frac12\ln2.
\end{equation}
The individual information quantities are thus
\begin{equation}\label{eq:endpointrates}
 \begin{aligned}
 I(X;A)&=H(A)-H(A\mid X)=s-r,\\
 I(X;B)&=H(B)-H(B\mid X)=\frac32\ln2=r.
 \end{aligned}
\end{equation}
Moreover, the EGC sum-rate bound is
\begin{equation}\label{eq:endpoint-sum-rate}
 H(p)+I(A;B)
 =\frac{17}{4}\ln2-\frac34\ln3=s.
\end{equation}
Thus all three inequalities in~\eqref{eq:EGC} hold
with equality at $(R_1,R_2)=(s-r,r)$.
Together with the zero side distortions verified above,
the lossless-central EGC bound establishes
\begin{equation}\label{eq:first-EGC-endpoint}
 (s-r,r)\in\calR_{\mathrm{EGC}}(p,0,0).
\end{equation}

To obtain the other endpoint, let
$\tau=(2\ 4)(3\ 5)$, acting elementwise on lists.
This permutation preserves $p$ and exchanges $\A$
and $\B$. Apply it to the preceding test distribution and
interchange the two reconstructions:
\begin{equation}\label{eq:exchanged-endpoint-distribution}
 (\widetilde X,\widetilde A,\widetilde B)
 =(\tau(X),\tau(B),\tau(A)).
\end{equation}
The transformed source still has distribution $p$, and the
transformed reconstructions belong to $\A$ and $\B$,
respectively. List membership is preserved, so their
side distortions remain zero.
Since the transformations are bijective,
\begin{equation}\label{eq:exchanged-endpoint-information}
 \begin{aligned}
 I(\widetilde X;\widetilde A)&=I(X;B)=r,\\
 I(\widetilde X;\widetilde B)&=I(X;A)=s-r,\\
 I(\widetilde A;\widetilde B)&=I(A;B).
 \end{aligned}
\end{equation}
The EGC inequalities therefore also establish
$(r,s-r)\in\calR_{\mathrm{EGC}}(p,0,0)$.

Time sharing between these two constructions fills
the segment joining $(s-r,r)$ and $(r,s-r)$.
Upward closure then gives
\begin{equation}\label{eq:sixegc-achievability}
 \begin{aligned}
 &\{(R_1,R_2):R_1\ge r,\ R_2\ge r,\
                   R_1+R_2\ge s\}\\
 &\qquad\subseteq\calR_{\mathrm{EGC}}(p,0,0).
 \end{aligned}
\end{equation}
Combining~\eqref{eq:sixegc-achievability} with the
converse inclusion established above
proves~\eqref{eq:sixegc}.


The construction extends to a one-parameter family of
source distributions while keeping both reconstruction
alphabets and distortion measures fixed.
Use the first grid in~\eqref{eq:sixgrids} with
probability $\theta\in(0,1)$ and the second with
probability $1-\theta$, choosing a cell uniformly
within the selected grid.

Symbols $0$ and $1$ occur in both grids, so each has
probability $\theta/4+(1-\theta)/4=1/4$.
Symbols $2$ and $3$ occur only in the first grid,
whereas symbols $4$ and $5$ occur only in the second.
The resulting source distribution is therefore
\begin{equation}\label{eq:sixtheta}
 p_\theta=
 \left(
 \frac14,\frac14,\frac\theta4,\frac\theta4,
 \frac{1-\theta}{4},\frac{1-\theta}{4}
 \right),
\end{equation}
with coordinates indexed by $0,1,\ldots,5$.
Its entropy is
\begin{align}\label{eq:sixtheta-entropy}
 H(p_\theta)
 &=-\frac12\ln\frac14
   -\frac{\theta}{2}\ln\frac{\theta}{4}
   -\frac{1-\theta}{2}\ln\frac{1-\theta}{4}\notag\\
 &=2\ln2+\frac12\hb(\theta).
\end{align}

We next solve the cover equations for this source.
For the first receiver, symbols $2$ and $3$ occur
only in the list $23$, giving
$u_{23}=2p_\theta(2)=\theta/2$.
Similarly, the equations at $4$ and $5$ give
$u_{04}=u_{15}=(1-\theta)/2$.
The equations at $0$ and $1$ are
$u_{01}+u_{04}=u_{01}+u_{15}=1/2$,
which force $u_{01}=\theta/2$.
Thus the first-side cover is
\begin{equation}\label{eq:theta-first-cover}
 u_{01}=u_{23}=\frac{\theta}{2},
 \qquad
 u_{04}=u_{15}=\frac{1-\theta}{2}.
\end{equation}

For the second receiver, the equations at $2$ and $3$
give $v_{02}=v_{13}=\theta/2$, while those at $4$ and
$5$ give $v_{45}=(1-\theta)/2$.
The equations at $0$ and $1$ then require
$v_{02}+v_{01}=v_{13}+v_{01}=1/2$,
so $v_{01}=(1-\theta)/2$.
The second-side cover is therefore
\begin{equation}\label{eq:theta-second-cover}
 v_{02}=v_{13}=\frac{\theta}{2},
 \qquad
 v_{01}=v_{45}=\frac{1-\theta}{2}.
\end{equation}
All coordinates have been forced by the cover
equations, and the resulting vectors satisfy every
constraint. Hence each of $\Q_1(p_\theta)$ and
$\Q_2(p_\theta)$ contains a single output distribution.

The list $01$ has positive probability at both
receivers for every $0<\theta<1$. Specifically,
\begin{equation}\label{eq:theta-cover-incompatibility}
 u_{01}v_{01}
 =\frac{\theta(1-\theta)}{4}>0,
 \qquad |01\cap01|=2.
\end{equation}
Thus the compatibility condition~\eqref{eq:compatible}
fails throughout the open parameter interval.
Since the source is still a mixture of the same
uniform grids, Theorem~\ref{thm:tight} applies for
every such $\theta$.

Consequently, the operational region equals the ZB
region and is a rectangle whose lower corner is
\begin{equation}\label{eq:thetacorner}
 R_1=R_2=r_\theta
 :=H(p_\theta)-\ln2
 =\ln2+\frac12\hb(\theta).
\end{equation}
More explicitly,
\begin{equation}\label{eq:theta-operational-region}
 \begin{aligned}
 \calR_\op(p_\theta,0,0)
 &=\calR_\ZB(p_\theta,0,0)\\
 &=\{(R_1,R_2):R_1\ge r_\theta,\ R_2\ge r_\theta\}.
 \end{aligned}
\end{equation}
For each fixed $\theta\in(0,1)$, the EGC region is
strictly smaller, and its minimum sum rate is strictly
greater than the operational value
$2r_\theta=2\ln2+\hb(\theta)$.

The original six-symbol source is recovered at
$\theta=1/2$. The receiver-exchange permutation
$(2\ 4)(3\ 5)$ maps $p_\theta$ to $p_{1-\theta}$,
so it preserves the source distribution precisely
at this balanced choice.
The exact EGC characterization~\eqref{eq:sixegc}
was established for that member of the family;
the argument above establishes ZB optimality and
strict EGC suboptimality throughout $0<\theta<1$.

\subsection{A Two-Letter EGC Improvement}\label{subsec:sixblock}

The six-symbol example also illustrates how blocking can
enlarge the EGC region. We construct a test channel for
two independent source symbols that achieves a normalized
sum rate strictly below the exact one-letter EGC minimum
in~\eqref{eq:sixegc}. Throughout this subsection, the source
distribution is the balanced distribution
in~\eqref{eq:sixp}, and both side distortion constraints
are zero.

Let $X^2=(X_1,X_2)$ have distribution $p\otimes p$.
Classify coordinate $\ell\in\{1,2\}$ as type $S$, $L$,
or $R$ according as $X_\ell$ belongs to $\{0,1\}$,
$\{2,3\}$, or $\{4,5\}$, respectively.
Writing $T_\ell$ for this type, we have
\begin{equation}\label{eq:block-type-probabilities}
 \Pr\{T_\ell=S\}=\frac12,
 \qquad
 \Pr\{T_\ell=L\}=\Pr\{T_\ell=R\}=\frac14.
\end{equation}
The two coordinate types are independent.
We use $LS$, for example, to denote the event that the
first coordinate has type $L$ and the second has type $S$.

We first specify the conditional distribution
$P_{A^2B^2\mid X^2}$.
At a coordinate of type $L$ or $R$, the outputs are
deterministic and do not depend on the other coordinate:
\begin{equation}\label{eq:block-fixed-coordinate-rule}
 (A_\ell,B_\ell)=
 \begin{cases}
  (23,02),&X_\ell=2,\\
  (23,13),&X_\ell=3,\\
  (04,45),&X_\ell=4,\\
  (15,45),&X_\ell=5.
 \end{cases}
\end{equation}
At a coordinate of type $S$, the rule depends on the
type of its partner, namely, the other coordinate.
When the partner has type $L$ or $R$, use the following
rule, choosing the two displayed outputs with equal
probability:
\begin{equation}\label{eq:block-mixed-coordinate-rule}
 \begin{array}{c|c|c}
 X_\ell&\text{Partner type}&
 \text{Equiprobable outputs }(A_\ell,B_\ell)\\ \hline
 0&L&(01,02),\ (04,02)\\
 1&L&(01,13),\ (15,13)\\
 0&R&(04,01),\ (04,02)\\
 1&R&(15,01),\ (15,13)
 \end{array}
\end{equation}
Thus a block containing exactly one $S$-coordinate
requires a single fair random choice.

It remains to specify the rule for two $S$-coordinates.
Fix $t\in[0,1]$.
In the following table, $A^2$ is deterministic given
$X^2$, while $B^2$ equals the entry in the last column
with probability $t$ and equals $(01,01)$ with
probability $1-t$:
\begin{equation}\label{eq:SSrule}
 \begin{array}{c|c|c}
 X^2&A^2&B^2\text{ with probability }t\\ \hline
 (0,0)&(04,04)&(02,02)\\
 (0,1)&(04,15)&(02,13)\\
 (1,0)&(15,04)&(13,02)\\
 (1,1)&(15,15)&(13,13)
 \end{array}
\end{equation}
The single random choice in~\eqref{eq:SSrule} couples
the two coordinates of $B^2$. It specifies part of the
block test channel $P_{A^2B^2\mid X^2}$ and does not
introduce a common auxiliary variable into the EGC
construction.

Inspection of
\eqref{eq:block-fixed-coordinate-rule}--\eqref{eq:SSrule}
shows that every possible output satisfies
\begin{equation}\label{eq:block-list-intersections}
 A_\ell\cap B_\ell=\{X_\ell\},
 \qquad \ell=1,2.
\end{equation}
In particular, each side list contains its source
symbol, so both side distortions are zero.
Moreover, the pair $(A^2,B^2)$ determines $X^2$, giving
\begin{equation}\label{eq:block-lossless-intersection}
 H(X^2\mid A^2,B^2)=0.
\end{equation}
Another useful property is
\begin{equation}\label{eq:block-conditional-independence}
 I(A^2;B^2\mid X^2)=0.
\end{equation}
Indeed, for each fixed source pair, at least one of the
two reconstruction vectors is deterministic.
For types $LS$ and $SL$, only $A^2$ is randomized.
For types $RS$, $SR$, and $SS$, only $B^2$ is randomized.
For the remaining types, both vectors are deterministic.
In every case, their conditional joint distribution
therefore factors.

Apply the lossless-central EGC construction to independent
copies of the supersource $X^2$, using $X^2$ itself as
the central refinement.
Dividing the rates per supersymbol by two gives the
following sufficient conditions on rates per original
source symbol:
\begin{subequations}\label{eq:block-EGC-rates}
\begin{align}
 R_1&\ge\frac12 I(X^2;A^2),\label{eq:block-EGC-rate1}\\
 R_2&\ge\frac12 I(X^2;B^2),\label{eq:block-EGC-rate2}\\
 R_1+R_2&\ge H(p)+\frac12 I(A^2;B^2).
 \label{eq:block-EGC-sum}
\end{align}
\end{subequations}
Here we used $H(X^2)=2H(p)$.
Applying~\eqref{eq:individualfit} with a constant common
variable and source $X^2$, and then using
\eqref{eq:block-lossless-intersection}
and~\eqref{eq:block-conditional-independence}, yields
\begin{align}\label{eq:block-rate-identity}
 &H(X^2)+I(A^2;B^2)\notag\\
 &\quad-I(X^2;A^2)-I(X^2;B^2)\notag\\
 &=H(X^2\mid A^2,B^2)+I(A^2;B^2\mid X^2)\notag\\
 &=0.
\end{align}
Consequently, the individual lower bounds
in~\eqref{eq:block-EGC-rates} can be attained
simultaneously, and their sum equals
\begin{align}\label{eq:uofT}
 u(t)
 &:=H(p)+\frac12 I(A^2;B^2)\notag\\
 &=H(p)+\frac12\bigl[
 H(A^2)+H(B^2)-H(A^2,B^2)\bigr].
\end{align}
This is the least normalized sum rate permitted by the
EGC construction for the specified block test distribution.

For later use, we also record the conditional entropies.
The events $LS$ and $SL$ have total probability $1/4$
and each produces one fair choice of $A^2$.
Similarly, $RS$ and $SR$ have total probability $1/4$
and each produces one fair choice of $B^2$.
The event $SS$ has probability $1/4$ and contributes
conditional entropy $\hb(t)$ to $B^2$.
Thus
\begin{subequations}\label{eq:block-conditional-entropies}
\begin{align}
 H(A^2\mid X^2)&=\frac14\ln2,
 \label{eq:block-conditional-HA}\\
 H(B^2\mid X^2)&=\frac14\ln2+\frac14\hb(t).
 \label{eq:block-conditional-HB}
\end{align}
\end{subequations}
The achievable individual rates are therefore
\begin{subequations}\label{eq:block-individual-rates}
\begin{align}
 R_1(t)&=\frac12H(A^2)-\frac18\ln2,
 \label{eq:block-individual-rate1}\\
 R_2(t)&=\frac12H(B^2)-\frac18\ln2-\frac18\hb(t).
 \label{eq:block-individual-rate2}
\end{align}
\end{subequations}

We next determine the output distributions needed
to evaluate~\eqref{eq:uofT}.
First consider the joint distribution $P_{A^2B^2}$.
Each of the four type patterns $LL$, $LR$, $RL$, and
$RR$ contains four possible source pairs.
Every such source pair has probability $1/64$ and
produces a deterministic joint output.
These patterns therefore contribute $16$ atoms,
each of mass $1/64$.

For each of the patterns $LS$ and $SL$, there are
four source pairs of probability $1/32$.
The fair choice of $A^2$ splits each source-pair
probability into two joint-output atoms of mass
$1/64$.
Together, these two patterns contribute another
$16$ atoms of mass $1/64$.
The same count applies to $RS$ and $SR$, with the
fair choice now made in $B^2$, giving another
$16$ atoms of mass $1/64$.

Finally, each of the four $SS$ source pairs has
probability $1/16$.
The two alternatives in~\eqref{eq:SSrule} therefore
give four joint-output atoms of mass $t/16$ and four
of mass $(1-t)/16$.
All the atoms counted above are distinct.
Indeed,~\eqref{eq:block-list-intersections} implies
that a joint output identifies its source pair,
so outputs arising from different source pairs
cannot coincide.
For a fixed source pair with two alternatives, the
alternatives differ in at least one side output.

For the $A^2$ marginal, the seven atoms containing
the list $23$ are
\begin{equation}\label{eq:block-A-seven-atoms}
 \begin{gathered}
 (23,23),\quad(23,01),\quad(01,23),\\
 (23,04),\quad(23,15),\quad
 (04,23),\quad(15,23).
 \end{gathered}
\end{equation}
Each has probability $1/16$.
The atom $(23,23)$ occurs on $LL$, whose probability
is $1/16$.
The atoms $(23,01)$ and $(01,23)$ arise from the
appropriate fair choices on $LS$ and $SL$,
respectively, and hence have probability
$(1/8)(1/2)=1/16$.
Each of the other four atoms receives probability
$1/32$ from a pattern involving one $L$-coordinate
and one $R$-coordinate, and another $1/32$ from a
pattern involving one $L$-coordinate and one
$S$-coordinate.

The remaining four $A^2$ atoms are
\begin{equation}\label{eq:block-A-four-atoms}
 (04,04),\quad(04,15),\quad
 (15,04),\quad(15,15).
\end{equation}
Each receives contributions from $RR$, $RS$, $SR$,
and $SS$, respectively, totaling
\begin{equation}\label{eq:block-A-four-mass}
 \frac1{64}+\frac1{32}+\frac1{32}+\frac1{16}
 =\frac9{64}.
\end{equation}
In particular, the entire $A^2$ marginal is independent
of $t$.

For the $B^2$ marginal, the seven atoms containing
the list $45$ are
\begin{equation}\label{eq:block-B-seven-atoms}
 \begin{gathered}
 (45,45),\quad(45,01),\quad(01,45),\\
 (45,02),\quad(45,13),\quad
 (02,45),\quad(13,45).
 \end{gathered}
\end{equation}
Again, each has probability $1/16$.
The atom $(45,45)$ occurs on $RR$.
The atoms $(45,01)$ and $(01,45)$ arise from the fair
choices on $RS$ and $SR$.
Each of the other four atoms receives probability
$1/32$ from a pattern involving one $R$-coordinate
and one $L$-coordinate, and another $1/32$ from a
pattern involving one $R$-coordinate and one
$S$-coordinate.

Each of the four atoms
\begin{equation}\label{eq:block-B-four-atoms}
 (02,02),\quad(02,13),\quad
 (13,02),\quad(13,13)
\end{equation}
receives contributions from $LL$, $LS$, $SL$, and
$SS$, respectively, totaling
\begin{equation}\label{eq:block-B-four-mass}
 \frac1{64}+\frac1{32}+\frac1{32}+\frac{t}{16}
 =\frac{5+4t}{64}.
\end{equation}
The only remaining $B^2$ atom is $(01,01)$.
It occurs for each of the four $SS$ source pairs
with conditional probability $1-t$, so
\begin{equation}\label{eq:block-B-common-list-mass}
 P_{B^2}(01,01)=\frac{1-t}{4}.
\end{equation}
These calculations establish every entry of
Table~\ref{tab:atoms}.

\begin{table}[t]
\caption{Positive atom masses of the two-letter EGC distribution
for $0<t<1$. The notation $m\times w$ means $m$ distinct
atoms, each of probability $w$.}
\label{tab:atoms}
\centering
\begin{tabular}{cl}
\toprule
distribution&Positive masses\\
\midrule
$P_{A^2}$
 &$7\times\tfrac1{16},\quad4\times\tfrac9{64}$\\[3pt]
$P_{B^2}$
 &$7\times\tfrac1{16},\quad
   4\times\tfrac{5+4t}{64},\quad
   1\times\tfrac{1-t}{4}$\\[3pt]
$P_{A^2B^2}$
 &$48\times\tfrac1{64},\quad
   4\times\tfrac t{16},\quad
   4\times\tfrac{1-t}{16}$\\
\bottomrule
\end{tabular}
\end{table}

To minimize~\eqref{eq:uofT} over this family, put
\begin{equation}\label{eq:block-variable-masses}
 b(t)=\frac{5+4t}{64},
 \qquad
 v(t)=\frac{1-t}{4}.
\end{equation}
Table~\ref{tab:atoms} gives
\begin{subequations}\label{eq:block-entropy-sums}
\begin{align}
 H(A^2)
 &=-\frac7{16}\ln\frac1{16}
   -\frac9{16}\ln\frac9{64},
 \label{eq:block-HA-sum}\\
 H(B^2)
 &=-\frac7{16}\ln\frac1{16}
   -4b(t)\ln b(t)-v(t)\ln v(t),
 \label{eq:block-HB-sum}\\
 H(A^2,B^2)
 &=-\frac34\ln\frac1{64}
   -\frac t4\ln\frac t{16}-\frac{1-t}{4}\ln\frac{1-t}{16}.
 \label{eq:block-HAB-sum}
\end{align}
\end{subequations}
The expressions extend continuously to $t=0$ and
$t=1$ under the convention $0\ln0=0$.

For $0<t<1$, differentiation is straightforward.
Since $b'(t)=1/16$ and $v'(t)=-1/4$, the constant
terms arising from differentiating $z\ln z$ cancel.
Consequently,
\begin{subequations}\label{eq:blockderivations}
\begin{align}
 \frac{d}{dt}H(B^2)
 &=-\frac14\bigl[\ln b(t)+1\bigr]
   +\frac14\bigl[\ln v(t)+1\bigr]\notag\\
 &=\frac14\ln\frac{v(t)}{b(t)},
 \label{eq:HBprime}\\
 \frac{d}{dt}H(A^2,B^2)
 &=-\frac14\left[\ln\frac t{16}+1\right]+\frac14\left[\ln\frac{1-t}{16}+1\right]\notag\\
 &=\frac14\ln\frac{1-t}{t},
 \label{eq:HABprime}\\
 u'(t)
 &=\frac18\ln\frac{v(t)}{b(t)}
   -\frac18\ln\frac{1-t}{t}\notag\\
 &=\frac18\ln\frac{16t}{5+4t}.
 \label{eq:uderivative}
\end{align}
\end{subequations}
Here $H(A^2)$ contributes no derivative because its
distribution does not depend on $t$.
Moreover,
\begin{equation}\label{eq:block-second-derivative}
 u''(t)
 =\frac18\left(\frac1t-\frac4{5+4t}\right)
 =\frac5{8t(5+4t)}>0.
\end{equation}
The unique stationary point satisfies
$16t=5+4t$, and hence is
\begin{equation}\label{eq:block-optimal-parameter}
 t_*=\frac5{12}.
\end{equation}
Equation~\eqref{eq:uderivative} is negative for
$t<t_*$ and positive for $t>t_*$.
Thus $t_*$ is the unique minimizer over the entire
parameter interval $[0,1]$.

At $t=t_*$, the variable masses are
\begin{equation}\label{eq:block-optimal-masses}
 \begin{aligned}
 b(t_*)&=\frac5{48},&
 v(t_*)&=\frac7{48},\\
 \frac{t_*}{16}&=\frac5{192},&
 \frac{1-t_*}{16}&=\frac7{192}.
 \end{aligned}
\end{equation}
Substituting these values into the entropy sums gives
\begin{subequations}\label{eq:blockoptimalentropies}
\begin{align}
 H(A^2)
 &=\frac{41}{8}\ln2-\frac98\ln3,
 \label{eq:blockHA}\\
 H(B^2)
 &=4\ln2+\frac9{16}\ln3
   -\frac5{12}\ln5-\frac7{48}\ln7,
 \label{eq:blockHB}\\
 H(A^2,B^2)
 &=6\ln2+\frac14\ln3
   -\frac5{48}\ln5-\frac7{48}\ln7.
 \label{eq:blockHAB}
\end{align}
\end{subequations}
Using $H(p)=\frac52\ln2$ in~\eqref{eq:uofT}, we obtain
\begin{equation}\label{eq:ublockvalue}
 u(5/12)
 =\frac{65}{16}\ln2
  -\frac{13}{32}\ln3
  -\frac5{32}\ln5.
\end{equation}

Recall that the exact one-letter EGC minimum sum rate is
$s=\frac{17}{4}\ln2-\frac34\ln3$.
Its difference from~\eqref{eq:ublockvalue} is
\begin{equation}\label{eq:blockimprovement}
 s-u(5/12)
 =\frac3{16}\ln2-\frac{11}{32}\ln3
   +\frac5{32}\ln5>0.
\end{equation}
Thus this two-letter construction achieves a rate pair
strictly outside the one-letter EGC region, while
satisfying the same zero side distortion constraints
and the lossless central requirement.

For completeness, the individual rates can also be
evaluated explicitly.
Using~\eqref{eq:block-individual-rates} and
$\hb(5/12)=\ln12-\frac5{12}\ln5-\frac7{12}\ln7$ gives
\begin{equation}\label{eq:block-optimal-rate-pair}
 \begin{aligned}
 R_1(5/12)
 &=\frac{39}{16}\ln2-\frac9{16}\ln3,\\
 R_2(5/12)
 &=\frac{13}{8}\ln2+\frac5{32}\ln\frac35.
 \end{aligned}
\end{equation}
Their sum is~\eqref{eq:ublockvalue}.

The receiver-exchange symmetry discussed above also
applies to this block construction.
Apply the permutation $(2\ 4)(3\ 5)$ separately to
both source coordinates and to every reconstruction
list, and interchange the two descriptions.
The resulting construction has the same source
distribution and distortion constraints, and achieves
the exchanged rate pair
$(R_2(5/12),R_1(5/12))$.
Equal time sharing between the two constructions
therefore achieves the symmetric pair
\begin{equation}\label{eq:block-symmetric-rate-pair}
 R_1=R_2=\frac12u(5/12).
\end{equation}

\begin{figure}[t]
\centering
\begin{tikzpicture}
\begin{axis}[
 width=\columnwidth,
 height=5.4cm,
 xmin=1.493,
 xmax=1.575,
 ymin=1.493,
 ymax=1.575,
 xlabel={$R_1$ (bits/symbol)},
 ylabel={$R_2$ (bits/symbol)},
 xtick={1.50,1.52,1.54,1.56},
 ytick={1.50,1.52,1.54,1.56},
 scaled ticks=false,
 tick label style={
  font=\footnotesize,
  /pgf/number format/fixed,
  /pgf/number format/precision=2,
  /pgf/number format/zerofill
 },
 label style={font=\footnotesize},
 grid=major,
 grid style={gray!18},
 legend style={
  font=\scriptsize,
  at={(0.98,0.98)},
  anchor=north east,
  draw=none,
  fill=white,
  cells={anchor=west}
 },
 legend image post style={line width=0.8pt}
]
\addplot[
 black,
 line width=1pt
] coordinates {
 (1.5,1.575)
 (1.5,1.5)
 (1.575,1.5)
};
\addlegendentry{ZB / operational boundary}

\addplot[
 blue!65!black,
 densely dashed,
 line width=1pt
] coordinates {
 (1.5,1.575)
 (1.5,1.561278124459)
 (1.561278124459,1.5)
 (1.575,1.5)
};
\addlegendentry{One-letter EGC boundary}

\addplot[
 only marks,
 mark=*,
 mark size=2pt,
 red!70!black
] coordinates {
 (1.527903859628,1.527903859628)
};
\addlegendentry{Two-letter EGC witness}
\end{axis}
\end{tikzpicture}
\caption{The six-symbol example near the operational
corner. Rates are expressed in bits per source symbol.
The marked point is achieved by equal time sharing
between the two-letter EGC construction and its
receiver-exchanged version. It lies outside the
one-letter EGC region.}
\label{fig:sixregion}
\end{figure}
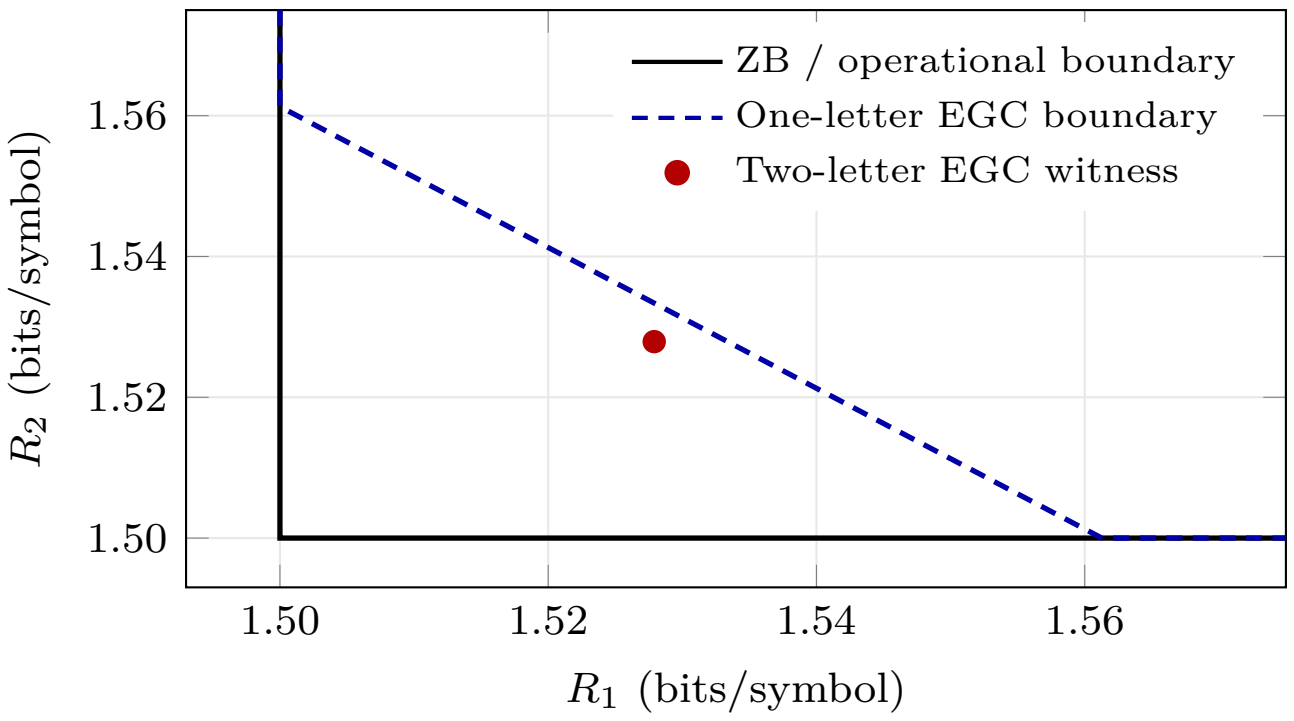

Converting from nats to bits, the three relevant
sum rates are
\begin{equation}\label{eq:block-numerical-comparison}
 \begin{aligned}
 \frac{s}{\ln2}
 &\approx3.061278124459,\\
 \frac{u(5/12)}{\ln2}
 &\approx3.055807719256,\\
 \frac{2r}{\ln2}
 &=3.
 \end{aligned}
\end{equation}
The symmetric pair in~\eqref{eq:block-symmetric-rate-pair}
has rate approximately $1.527903859628$ bits per
source symbol at each receiver.
Figure~\ref{fig:sixregion} compares this pair with
the one-letter EGC and operational boundaries.
The minimization above is over the specified
one-parameter family of block test channels;
it does not establish that~\eqref{eq:ublockvalue}
is the optimal two-letter EGC sum rate.

\section{Proof of Theorem~\ref{thm:nontight} and the Ternary Example}\label{sec:proof2}
\subsection{A Bound Uniform Over All Common Auxiliaries}
\label{subsec:uniform}

We first prove~\eqref{eq:globallower}.
Fix the coefficients and functional introduced
in~\eqref{eq:cost}--\eqref{eq:functional}, and assume
the global inequality~\eqref{eq:globalhyp}.
Let $P_{XWAB}$ be any feasible test distribution in the
lossless-central ZB formulation.
For each $w$ with $P_W(w)>0$, write
\begin{equation}\label{eq:conditional-ZB-distributions}
 P_w=P_{XAB\mid W=w},
 \qquad
 \pi_w=P_W(w).
\end{equation}
All sums over $w$ below are restricted to these
positive-probability values.

The conditional distributions $P_w$ need not have source
marginal $p$ individually. Rather, their source
marginals satisfy the mixture constraint
\begin{equation}\label{eq:conditional-source-mixture}
 \sum_w\pi_w(P_w)_X(x)=p(x),
 \qquad x\in\X.
\end{equation}
Thus a lower bound on $\F_c(P)$ restricted to distributions
with $P_X=p$ would not, in general, apply to the
individual components $P_w$.
The unrestricted hypothesis~\eqref{eq:globalhyp}
allows us to bound every component of this
decomposition.

To relate this componentwise bound to the ZB
sum rate, average the functional over $W$.
Conditional entropy and conditional mutual
information are the corresponding averages under
the distributions $P_w$, while the cost term averages by
the distribution of total expectation. Consequently,
\begin{align}\label{eq:conditional-functional-average}
 \sum_w\pi_w\F_c(P_w)
 &=I(A;B\mid W)-H(X\mid W)\notag\\
 &\quad+\sum_w\pi_w\E_{P_w}c(X,A,B)\notag\\
 &=I(A;B\mid W)-H(X\mid W)\notag\\
 &\quad+\alpha\E d_1(X,A)+\beta\E d_2(X,B)
       -\ip{\lambda}{p},
\end{align}
where
$\ip{\lambda}{p}:=\sum_xp(x)\lambda(x)$.
In the last equality, we used~\eqref{eq:cost}
and $P_X=p$, which gives
$\E\lambda(X)=\ip{\lambda}{p}$.

Expanding $I(X;W)=H(p)-H(X\mid W)$ and then
using~\eqref{eq:conditional-functional-average}
gives
\begin{align}\label{eq:averagefunctional}
 &H(p)+I(X;W)+I(A;B\mid W)\notag\\
 &=2H(p)+I(A;B\mid W)-H(X\mid W)\notag\\
 &=2H(p)+\sum_w\pi_w\F_c(P_w)
   +\ip{\lambda}{p}\notag\\
 &\qquad-\alpha\E d_1(X,A)-\beta\E d_2(X,B).
\end{align}
This identity isolates the dependence on the
common auxiliary in the averaged functional
and the averaged side distortions.

By~\eqref{eq:globalhyp}, each term $\F_c(P_w)$
is at least $K$. Since the weights sum to one,
\begin{equation}\label{eq:averaged-global-bound}
 \sum_w\pi_w\F_c(P_w)
 \ge\sum_w\pi_w K
 =K.
\end{equation}
Moreover, feasibility of the test distribution and
nonnegativity of $\alpha,\beta$ imply
\begin{equation}\label{eq:weighted-distortion-bound}
 -\alpha\E d_1(X,A)-\beta\E d_2(X,B)\ge-\alpha D_1-\beta D_2.
\end{equation}

Combining~\eqref{eq:averagefunctional},
\eqref{eq:averaged-global-bound},
and~\eqref{eq:weighted-distortion-bound}, we obtain
\begin{align}\label{eq:uniform-test-distribution-bound}
 &H(p)+I(X;W)+I(A;B\mid W)\notag\\
 &\qquad\ge
 2H(p)+\ip{\lambda}{p}+K-\alpha D_1-\beta D_2.
\end{align}
For the fixed source distribution, distortion budgets, and
coefficients, the right-hand side is independent
of the entire feasible test distribution $P_{XWAB}$.
Taking the minimum over the feasible test distributions
in~\eqref{eq:sumdef-singleletter} therefore yields
\begin{equation}\label{eq:supportlower}
 S_\ZB(p,D_1,D_2)
 \ge 2H(p)+\ip{\lambda}{p}+K-\alpha D_1-\beta D_2.
\end{equation}


It remains to express this lower bound in terms
of the reference distribution $q$.
Under the choices in~\eqref{eq:eta}, evaluating
the functional at $q$ gives
\begin{align}\label{eq:reference-functional-value}
 K+\eta
 &=\F_c(q)\notag\\
 &=I_q(A;B)-H(p)
   +\alpha D_1+\beta D_2-\ip{\lambda}{p}.
\end{align}
Here we used $q_X=p$ and the definitions of
$D_1,D_2$ in~\eqref{eq:eta}.
Rearranging~\eqref{eq:reference-functional-value}
gives the exact identity
\begin{align}\label{eq:etaidentity}
 &2H(p)+\ip{\lambda}{p}+K-\alpha D_1-\beta D_2
 \notag\\
 &\qquad=H(p)+I_q(A;B)-\eta.
\end{align}
Equations~\eqref{eq:supportlower}
and~\eqref{eq:etaidentity} establish
\eqref{eq:globallower}.

The scope of this bound is the ZB inner region:
the minimization in~\eqref{eq:sumdef-singleletter}
ranges over ZB test distributions.
An operationally achievable sum rate below
the right-hand side of~\eqref{eq:supportlower}
therefore certifies a strict separation from
that region.
The next subsection evaluates the two-letter
construction needed for this comparison.

\subsection{The Exact Two-Letter Comparison}
\label{subsec:pairproof}

We now evaluate $S_2(q,h,\varepsilon)$ for the joint
distribution~\eqref{eq:two-letter-joint-distribution}.
We use the marginal and distortion identities already
established in Section~\ref{subsec:main2}.
In particular, the unconditional distribution satisfies
\begin{equation}\label{eq:pm_average}
 P_{Z_1Z_2}
 =\frac12(P_++P_-)
 =q\otimes q,
\end{equation}
so $P_{X_1X_2}=p\otimes p$ and $H(X^2)=2H(p)$.
Unless a subscript specifies otherwise, all information
quantities below are evaluated under the joint
distribution~\eqref{eq:two-letter-joint-distribution}.

Fix $\sigma\in\{+,-\}$.
By~\eqref{eq:pm-first-marginal}
and~\eqref{eq:pm-second-marginal}, each coordinate
has distribution $q$ under $P_\sigma$.
Consequently, for $V=X,A,B,Y$, both $V_1$ and $V_2$
have distribution $q_V$, and
\begin{align}\label{eq:pairentropyidentity}
 H_{P_\sigma}(V_1,V_2)
 &=H_{P_\sigma}(V_1)+H_{P_\sigma}(V_2)-I_{P_\sigma}(V_1;V_2)\notag\\
 &=2H_q(V)-I_{P_\sigma}(V_1;V_2).
\end{align}
The last term accounts for the dependence between
the two coordinates under the conditional distribution
$P_\sigma$.

To apply this identity to the sum-rate expression,
observe that $(A^2,B^2)$ and $(Y_1,Y_2)$ contain
the same variables in a different order.
Their joint entropies therefore agree.
Expanding the mutual information and applying
\eqref{eq:pairentropyidentity} to each entropy gives
\begin{align}\label{eq:pairFexpand}
 &I_{P_\sigma}(A^2;B^2)-H_{P_\sigma}(X^2)\notag\\
 &=H_{P_\sigma}(A_1,A_2)
   +H_{P_\sigma}(B_1,B_2)\notag\\
 &\quad-H_{P_\sigma}(Y_1,Y_2)
   -H_{P_\sigma}(X_1,X_2)\notag\\
 &=2[I_q(A;B)-H(p)]\notag\\
 &\quad+I_{P_\sigma}(Y_1;Y_2)
   +I_{P_\sigma}(X_1;X_2)\notag\\
 &\quad-I_{P_\sigma}(A_1;A_2)
   -I_{P_\sigma}(B_1;B_2).
\end{align}
Here the one-coordinate entropy terms combine
through
$H_q(A)+H_q(B)-H_q(Y)=I_q(A;B)$.
The signs of the remaining terms follow directly
from~\eqref{eq:pairentropyidentity}: the entropies
of $A^2$ and $B^2$ enter positively, whereas those
of $(Y_1,Y_2)$ and $X^2$ are subtracted.

Next, expand
$I(X^2;W)=H(X^2)-H(X^2\mid W)$
in the definition~\eqref{eq:S2-definition}.
This yields
\begin{align}\label{eq:pairrateexpand}
 S_2
 &=H(X^2)
   +\frac12\bigl[
      I(A^2;B^2\mid W)-H(X^2\mid W)
     \bigr]\notag\\
 &=2H(p)
   +\frac14\sum_{\sigma\in\{+,-\}}
     \bigl[
      I_{P_\sigma}(A^2;B^2)
      -H_{P_\sigma}(X^2)
     \bigr]\notag\\
 &=H(p)+I_q(A;B)+\Delta_\varepsilon.
\end{align}
The factor $1/4$ in the second equality combines
the normalization by two source symbols with the
probability $1/2$ of each value of $W$.
For the last equality, the constant term
$2[I_q(A;B)-H(p)]$ in~\eqref{eq:pairFexpand}
contributes $I_q(A;B)-H(p)$ after summation and
normalization. The four remaining terms contribute
exactly $\Delta_\varepsilon$, as defined
in~\eqref{eq:Delta}.
Thus~\eqref{eq:pairrateexpand} proves the exact
identity~\eqref{eq:twoexact}.

The contribution of the common auxiliary can also
be identified explicitly.
Using~\eqref{eq:pairentropyidentity} with $V=X$,
we obtain
\begin{align}\label{eq:commoncost}
 I(X_1,X_2;W)
 &=H(X^2)-H(X^2\mid W)\notag\\
 &=2H(p)
   -\frac12\sum_{\sigma\in\{+,-\}}
      H_{P_\sigma}(X_1,X_2)\notag\\
 &=2H(p)
   -\frac12\sum_{\sigma\in\{+,-\}}
      \bigl[2H(p)-I_{P_\sigma}(X_1;X_2)\bigr]
      \notag\\
 &=\frac12\sum_{\sigma\in\{+,-\}}
      I_{P_\sigma}(X_1;X_2).
\end{align}
Unconditionally, $I(X_1;X_2)=0$
by~\eqref{eq:pm_average}.
The mutual informations on the right-hand side
of~\eqref{eq:commoncost}, however, are evaluated
under the conditional distributions $P_\sigma$ and can
be positive.
After normalization by two, the common-auxiliary
contribution to the sum rate is therefore
$\frac14\sum_\sigma I_{P_\sigma}(X_1;X_2)$,
which is precisely the positive $X$ term
in~\eqref{eq:Delta}.

We next verify explicitly that the computed sum
rate can be attained while satisfying the individual
ZB rate constraints.
Applying~\eqref{eq:individualfit} to the block
variables and dividing by two gives
\begin{align}\label{eq:pair-individual-feasibility}
 &S_2-\frac12 I(X^2;W,A^2)
      -\frac12 I(X^2;W,B^2)\notag\\
 &=\frac12 H(X^2\mid W,A^2,B^2)+\frac12 I(A^2;B^2\mid X^2,W)\notag\\
 &\ge0.
\end{align}
Hence the normalized rate pair
\begin{equation}\label{eq:pair-rate-allocation}
 R_1=\frac12 I(X^2;W,A^2),
 \qquad
 R_2=S_2-R_1
\end{equation}
satisfies both individual rate inequalities and
has sum $S_2$.
The normalized side distortions equal $D_1,D_2$
by~\eqref{eq:pm-normalized-distortion1}
and~\eqref{eq:pm-normalized-distortion2}.
Together with the central refinement $X^2$,
these facts show that the rate pair
in~\eqref{eq:pair-rate-allocation} is achievable
for the original source by applying the
lossless-central ZB construction to independent
source pairs.


Finally, combine~\eqref{eq:pairrateexpand} with
the single-letter lower bound~\eqref{eq:globallower}.
Under~\eqref{eq:strictcriterion},
\begin{align}\label{eq:certified-two-letter-gap}
 &S_\ZB(p,D_1,D_2)-S_2(q,h,\varepsilon)\ge-\eta-\Delta_\varepsilon>0.
\end{align}
The constructed rate pair is operationally achievable,
but its sum is strictly smaller than the minimum
sum rate in the single-letter ZB region.
It therefore lies outside that region, with a
certified sum-rate separation of at least
$-\eta-\Delta_\varepsilon$.
This completes the proof of
Theorem~\ref{thm:nontight}.

\subsection{Local Expansion and the Limitation of Product Perturbations}
\label{subsec:local}

We retain the notation
in~\eqref{eq:hVdef}--\eqref{eq:kappa}.
We first derive the expansion~\eqref{eq:Deltaexp}
and a finite remainder bound. We then relate its
quadratic coefficient to the second variation of
the one-letter functional.

Fix a function $V=V(Z)$ and restrict attention to
$v_1,v_2\in\supp(q_V)$.
Marginalizing~\eqref{eq:pm} over the source triples
that produce these values gives
\begin{align}\label{eq:projectedmarginal}
 &P_{\pm,V_1V_2}(v_1,v_2)\notag\\
 &=\sum_{\substack{z_1:V(z_1)=v_1\\
                   z_2:V(z_2)=v_2}}
 q(z_1)q(z_2)
 [1\pm\varepsilon h(z_1,z_2)]\notag\\
 &=q_V(v_1)q_V(v_2)
 [1\pm\varepsilon h_V(v_1,v_2)].
\end{align}
The last equality follows from~\eqref{eq:hVdef}:
after division by $q_V(v_1)q_V(v_2)$, the weighted
sum involving $h$ is its conditional expectation
under $q\otimes q$.
Values outside $\supp(q_V)$ have zero probability
under both projected distributions and make no contribution.

The centering condition also passes to $h_V$.
Indeed, for every $v_1\in\supp(q_V)$,
\begin{align}\label{eq:projected-centering}
 &\sum_{v_2}q_V(v_2)h_V(v_1,v_2)\notag\\
 &=\sum_{z_1:V(z_1)=v_1}
   \frac{q(z_1)}{q_V(v_1)}
   \sum_{z_2}q(z_2)h(z_1,z_2)\notag\\
 &=0,
\end{align}
where the last equality uses~\eqref{eq:center}.
The corresponding column identity follows in
the same way, or from the symmetry of $h_V$.
Thus the two coordinate marginals
in~\eqref{eq:projectedmarginal} are both $q_V$.
Furthermore,
\begin{equation}\label{eq:hVzero}
 \E_{q_V\otimes q_V}h_V=0,
 \qquad
 \norm{h_V}_\infty\le\norm{h}_\infty.
\end{equation}
The first assertion follows by averaging
\eqref{eq:projected-centering} over $v_1$.
The second follows because each value of $h_V$
is a weighted average of values of $h$.
In particular, the standing assumption
$\varepsilon\norm{h}_\infty<1$ ensures that
$1\pm\varepsilon h_V$ is strictly positive
on $\supp(q_V)^2$.

Since the coordinate marginals remain $q_V$,
the likelihood ratio of the joint distribution to the
product of its marginals is
$1\pm\varepsilon h_V$.
The definition of mutual information therefore
gives the exact formula
\begin{align}\label{eq:MIexplicit}
 I_{P_\pm}(V_1;V_2)
 &=\sum_{v_1,v_2}P_{\pm,V_1V_2}(v_1,v_2)
   \ln\frac{P_{\pm,V_1V_2}(v_1,v_2)}
            {q_V(v_1)q_V(v_2)}\notag\\
 &=\E_{q_V\otimes q_V}
   \bigl[(1\pm\varepsilon h_V)
          \ln(1\pm\varepsilon h_V)\bigr].
\end{align}

Averaging the two signs leads to an even function.
For $|t|<1$, define
\begin{subequations}\label{eq:jfunction}
\begin{align}
 j(t)
 &=\frac12\bigl[
   (1+t)\ln(1+t)+(1-t)\ln(1-t)
   \bigr],
 \label{eq:jt}\\
 \J_V(\varepsilon)
 &=\frac12\sum_{\sigma\in\{+,-\}}
   I_{P_\sigma}(V_1;V_2)\notag\\
 &=\E_{q_V\otimes q_V}j(\varepsilon h_V).
 \label{eq:JV}
\end{align}
\end{subequations}
Here and below, expectations of functions of $h_V$
are taken under $q_V\otimes q_V$.

Direct differentiation gives
\begin{equation}\label{eq:j-derivatives}
 \begin{gathered}
 j(0)=j'(0)=0,\\
 j'(t)=\frac12\ln\frac{1+t}{1-t},
 \qquad
 j''(t)=\frac1{1-t^2}.
 \end{gathered}
\end{equation}
On every compact subinterval of $(-1,1)$, the
geometric series for $j''$ converges uniformly.
Integrating it twice and using
$j(0)=j'(0)=0$ yields
\begin{align}\label{eq:jseries}
 j(t)
 &=\sum_{m=1}^{\infty}
   \frac{t^{2m}}{(2m)(2m-1)}\notag\\
 &=\frac{t^2}{2}+\frac{t^4}{12}
   +\frac{t^6}{30}+\cdots.
\end{align}
For fixed $q$ and $h$, substitution
into~\eqref{eq:JV} gives
\begin{equation}\label{eq:J-local-expansion}
 \J_V(\varepsilon)
 =\frac{\varepsilon^2}{2}\norm{h_V}_2^2
  +O(\varepsilon^4).
\end{equation}
The norm here is precisely the weighted norm
defined in~\eqref{eq:hVnorm}.

Equations~\eqref{eq:Delta} and~\eqref{eq:JV}
give the exact identity
\begin{equation}\label{eq:Deltaj}
 \begin{aligned}
 \Delta_\varepsilon
 =\frac12\bigl[
 &\J_Y(\varepsilon)+\J_X(\varepsilon)-\J_A(\varepsilon)-\J_B(\varepsilon)
 \bigr].
 \end{aligned}
\end{equation}
Combining~\eqref{eq:J-local-expansion}
and~\eqref{eq:Deltaj} proves~\eqref{eq:Deltaexp}.
In particular, the factor $1/4$ in that expansion
is the product of the factor $1/2$
in~\eqref{eq:Deltaj} and the quadratic coefficient
$1/2$ in~\eqref{eq:jseries}.

The same series provides an explicit remainder
estimate. If $|t|\le\rho<1$, then
\begin{align}\label{eq:jremainder}
 0
 &\le j(t)-\frac{t^2}{2}\notag\\
 &=\sum_{m=2}^{\infty}
   \frac{t^{2m}}{(2m)(2m-1)}\notag\\
 &\le\frac1{12}\sum_{m=2}^{\infty}t^{2m}\notag\\
 &=\frac{t^4}{12(1-t^2)}
 \le\frac{t^4}{12(1-\rho^2)}.
\end{align}
The first inequality uses the nonnegativity of
all terms in the series, and the second uses
$(2m)(2m-1)\ge12$ for $m\ge2$.

Set $\rho=\varepsilon\norm{h}_\infty<1$.
By~\eqref{eq:hVzero}, the estimate applies to
$t=\varepsilon h_V(v_1,v_2)$ at every point.
Averaging therefore gives
\begin{align}\label{eq:J-remainder}
 0
 &\le
 \J_V(\varepsilon)
 -\frac{\varepsilon^2}{2}\norm{h_V}_2^2
 \notag\\
 &\le
 \frac{\varepsilon^4\E h_V^4}
      {12(1-\varepsilon^2\norm{h}_\infty^2)}.
\end{align}
To upper-bound~\eqref{eq:Deltaj}, apply the upper
estimate in~\eqref{eq:J-remainder} to $\J_Y,\J_X$
and the lower estimate to $\J_A,\J_B$.
This gives
\begin{equation}\label{eq:Deltaremainder}
 \Delta_\varepsilon
 \le\frac{\varepsilon^2}{4}\kappa(h)+
 \frac{\varepsilon^4
       [\E h_Y^4+\E h_X^4]}
      {24(1-\varepsilon^2\norm{h}_\infty^2)}.
\end{equation}
Thus adding $\eta$ to the right-hand side
of~\eqref{eq:Deltaremainder} gives an explicit
sufficient test for~\eqref{eq:strictcriterion}.
The ternary example instead evaluates the exact
finite expression~\eqref{eq:Deltaj}.

We next give an operator interpretation of the
quadratic coefficient.
Let $\mathcal H=L^2_0(q)$ be the finite-dimensional
space of zero-mean real functions on $\supp(q)$,
with inner product
\begin{equation}\label{eq:one-letter-inner-product}
 \ip{g_1}{g_2}_q
 =\sum_zq(z)g_1(z)g_2(z).
\end{equation}
For a function $V$ of $Z$, define
$\Pi_Vg=\E_q[g\mid V]$, viewed as a function of $Z$.
The operator $\Pi_V$ is the orthogonal projection
from $\mathcal H$ onto its subspace of zero-mean
functions of $V$.
Consequently, $\Pi_V$ is self-adjoint and
idempotent, and
$\norm{\Pi_Vg}_2\le\norm{g}_2$.

The product space $\mathcal H\otimes\mathcal H$
is identified with finite sums of functions
$g_1(z_1)g_2(z_2)$ with $g_1,g_2\in\mathcal H$.
Its inner product is the weighted inner product
under $q\otimes q$.
The two centering conditions on $h$ make it
orthogonal to every function of $z_1$ alone
and every function of $z_2$ alone.
Since
$L^2(q)=\operatorname{span}\{1\}\oplus\mathcal H$,
these conditions place $h$ in
$\mathcal H\otimes\mathcal H$.

When necessary, we identify a function of
$(V_1,V_2)$ with the corresponding function of
$(Z_1,Z_2)$ obtained by composition with $V$.
This identification preserves its weighted
$L^2$ norm.
Under this convention, independence under
$q\otimes q$ gives
\begin{equation}\label{eq:tensorprojection}
 h_V=(\Pi_V\otimes\Pi_V)h.
\end{equation}
To verify this identity, first take
$h=g_1\otimes g_2$.
Conditioning on $(V_1,V_2)$ factors the conditional
expectation into
$(\Pi_Vg_1)\otimes(\Pi_Vg_2)$.
The identity then extends to every $h$ by linearity.

Because $\Pi_V\otimes\Pi_V$ is also an orthogonal
projection,
\begin{align}\label{eq:projected-norm-identity}
 \norm{h_V}_2^2
 &=\norm{(\Pi_V\otimes\Pi_V)h}_2^2\notag\\
 &=\ip{h}{(\Pi_V\otimes\Pi_V)h}_{q\otimes q}.
\end{align}
Substituting this identity into~\eqref{eq:kappa}
gives
\begin{equation}\label{eq:Qoperator}
 \begin{aligned}
 \kappa(h)
 &=\ip{h}{\mathsf Qh}_{q\otimes q},\\
 \mathsf Q
 &=\Pi_Y\otimes\Pi_Y+\Pi_X\otimes\Pi_X\\
 &\quad-\Pi_A\otimes\Pi_A-\Pi_B\otimes\Pi_B.
 \end{aligned}
\end{equation}
The admissible perturbations are the symmetric
elements of this centered product space.

Suppose now that $X$ is a function of $(A,B)$
under $q$.
Then $Y=(A,B)$ determines the entire triple
$Z=(X,A,B)$ on $\supp(q)$.
Every function of $Z$ is therefore a function
of $Y$ on this support, and $\Pi_Y$ is the
identity on $\mathcal H$.
This observation connects the one-letter second
variation to identical product perturbations.

\begin{lemma}[Nonnegativity along identical product directions]
\label{lem:rankone}
Suppose $X$ is a function of $(A,B)$ under $q$,
and $q$ is a local minimizer of $\F_c$ relative to
its support face, namely, among probability distributions
supported on $\supp(q)$ with unrestricted source
marginal. Then
$\kappa(g\otimes g)\ge0$ for every $g\in\mathcal H$,
where
$(g\otimes g)(z_1,z_2)=g(z_1)g(z_2)$.
\end{lemma}

\begin{proof}
The conclusion is immediate for $g=0$.
For a nonzero $g\in\mathcal H$, consider
\begin{equation}\label{eq:one-letter-perturbation}
 q_t(z)=q(z)[1+tg(z)].
\end{equation}
Since $\E_qg=0$, this function sums to one.
For $|t|\norm{g}_\infty<1$, it is positive on
$\supp(q)$ and zero outside that support.
Thus $q_t$ remains in the same support face
for all sufficiently small positive and negative
$t$.

For any function $V$ of $Z$, its marginal under
$q_t$ is
\begin{align}\label{eq:one-letter-projected-perturbation}
 q_{t,V}(v)
 &=\sum_{z:V(z)=v}q(z)[1+tg(z)]\notag\\
 &=q_V(v)
   \bigl[1+t\E_q[g\mid V=v]\bigr].
\end{align}
Each marginal probability is affine in $t$.
Differentiating its entropy twice therefore gives
\begin{align}\label{eq:entropysecond}
 \left.\frac{d^2}{dt^2}H_{q_t}(V)\right|_{t=0}
 &=-\sum_v
   \frac{\bigl(q_V(v)\E_q[g\mid V=v]\bigr)^2}
        {q_V(v)}\notag\\
 &=-\sum_vq_V(v)
   \bigl(\E_q[g\mid V=v]\bigr)^2\notag\\
 &=-\norm{\Pi_Vg}_2^2.
\end{align}
All sums are over $\supp(q_V)$, where the
denominators are positive.

The expected cost is affine along this path:
$\E_{q_t}c=\E_qc+t\E_q[gc]$.
It therefore contributes no second derivative.
Expanding
$I(A;B)=H(A)+H(B)-H(Y)$
in~\eqref{eq:functional}, applying
\eqref{eq:entropysecond}, and using $\Pi_Y=\mathsf I$,
we find that the second derivative of $\F_c(q_t)$
at zero is
\begin{equation}\label{eq:oneletterHessian}
 \norm{g}_2^2+\norm{\Pi_Xg}_2^2
 -\norm{\Pi_Ag}_2^2-\norm{\Pi_Bg}_2^2
 \ge0.
\end{equation}
The inequality follows from local minimality,
since the path is feasible for both signs of $t$.

First normalize $g$ so that $\norm{g}_2=1$, and put
\begin{equation}\label{eq:product-projection-energies}
 x=\norm{\Pi_Xg}_2^2,\qquad
 a=\norm{\Pi_Ag}_2^2,\qquad
 b=\norm{\Pi_Bg}_2^2.
\end{equation}
Since orthogonal projections are contractions,
$x,a,b\in[0,1]$.
Equation~\eqref{eq:oneletterHessian} becomes
$a+b\le1+x$.

We claim that $a^2+b^2\le1+x^2$.
If $a+b\le1$, then
\begin{equation}\label{eq:product-small-sum}
 a^2+b^2\le(a+b)^2\le1\le1+x^2.
\end{equation}
If $a+b\ge1$, the inequalities $a,b\le1$ imply
$(1-a)(1-b)\ge0$, or $ab\ge a+b-1$.
Moreover, $0\le a+b-1\le x$.
It follows that
\begin{align}\label{eq:scalarproductineq}
 a^2+b^2
 &=(a+b)^2-2ab\notag\\
 &\le(a+b)^2-2(a+b-1)\notag\\
 &=1+(a+b-1)^2\notag\\
 &\le1+x^2.
\end{align}

Now set $h=g\otimes g$.
This kernel is symmetric and centered in both
coordinates because $\E_qg=0$.
Equation~\eqref{eq:tensorprojection} gives
$h_V=(\Pi_Vg)\otimes(\Pi_Vg)$, and independence
under the product reference distribution implies
\begin{equation}\label{eq:product-projected-norm}
 \norm{h_V}_2^2
 =\left(\E_q[(\Pi_Vg)^2]\right)^2
 =\norm{\Pi_Vg}_2^4.
\end{equation}
Since $\Pi_Y=\mathsf I$ and $\norm{g}_2=1$,
we conclude that
\begin{equation}\label{eq:product-kappa}
 \kappa(g\otimes g)
 =1+x^2-a^2-b^2
 \ge0.
\end{equation}

For an arbitrary nonzero $g$, apply the normalized
argument to $\widetilde g=g/\norm{g}_2$.
The quadratic dependence of $\kappa$ on its kernel
gives
\begin{equation}\label{eq:product-homogeneity}
 \kappa(g\otimes g)
 =\norm{g}_2^4
   \kappa(\widetilde g\otimes\widetilde g)
 \ge0.
\end{equation}
This completes the proof.
\end{proof}

The proof uses local minimality only to obtain
the second-variation inequality
\eqref{eq:oneletterHessian}.
Consequently, the same conclusion holds whenever
that quadratic form is nonnegative for every
$g\in\mathcal H$, even if stationarity or local
optimality of $q$ has not been established.
This observation is useful for the reference distribution
in the ternary example.

Lemma~\ref{lem:rankone} shows that, under its
hypotheses, a search restricted to identical
product kernels cannot produce a negative
quadratic coefficient in~\eqref{eq:Deltaexp}.
Its conclusion concerns the second-order term:
when $\kappa(g\otimes g)=0$, the lemma does not
determine the sign of the higher-order terms
or of a finite perturbation.

The distinction between product kernels and
general kernels is also visible in the operators.
The one-letter second variation involves
$\mathsf I+\Pi_X-\Pi_A-\Pi_B$, whereas
\eqref{eq:Qoperator} contains the tensor products
of the projections separately.
Nonnegativity of the quadratic form on individual
vectors $g\otimes g$ does not control the mixed
bilinear terms that arise when such vectors
are combined. Thus the lemma does not establish
positive semidefiniteness of $\mathsf Q$ on the
full symmetric subspace of
$\mathcal H\otimes\mathcal H$.

The ternary example below uses a general centered
symmetric matrix and verifies the finite
criterion~\eqref{eq:strictcriterion} through the
exact expression~\eqref{eq:Deltaj}.
Its certification does not assume that the
reference distribution is an exact minimizer of $\F_c$.

\subsection{A Global Functional Certificate}
\label{subsec:dual}

We next give a sufficient condition for verifying
the global inequality~\eqref{eq:globalhyp}.
The condition replaces optimization over the full
joint distribution of $(X,A,B)$ by inequalities indexed by
the marginal distribution of $B$.
An auxiliary probability vector on $\X$ provides
a certificate for each such marginal.

\begin{lemma}[A marginal dual bound]\label{lem:dual}
Let $r=(r(x))_{x\in\X}$ be a strictly positive
probability vector on $\X$, and define
\begin{equation}\label{eq:Wr}
 W_r(a,b)
 =\max_{x\in\X}
   \frac{\exp[-c(x,a,b)]}{r(x)},
 \qquad (a,b)\in\A\times\B.
\end{equation}
For every joint distribution $P$ of $(X,A,B)$,
\begin{equation}\label{eq:dualbound}
 \F_c(P)
 \ge-\ln\left(
 \max_{a\in\A}
 \sum_{b\in\B}P_B(b)W_r(a,b)
 \right).
\end{equation}
Consequently, suppose that for every probability
vector $v=(v_b)_{b\in\B}$, there exists a strictly
positive probability vector $r$ on $\X$ satisfying
\begin{equation}\label{eq:dualsufficient}
 \max_{a\in\A}\sum_{b\in\B}v_bW_r(a,b)
 \le e^{-K}.
\end{equation}
Then~\eqref{eq:globalhyp} holds.
\end{lemma}

\begin{proof}
Fix an arbitrary joint distribution $P$ and a strictly
positive probability vector $r$.
There is no requirement that $r$ coincide with
the source marginal $P_X$.
Its strict positivity ensures that
$\KL(P_X\Vert r)$ is finite, even when some
entries of $P_X$ vanish.
The relative-entropy identity gives
\begin{align}\label{eq:sourceKL}
 -H_P(X)
 &=\KL(P_X\Vert r)+\E_P\ln r(X)\notag\\
 &\ge\E_P\ln r(X).
\end{align}

The definition~\eqref{eq:Wr} supplies a pointwise
bound for the remaining source-dependent term.
For every $(x,a,b)$,
\begin{align}\label{eq:dual-pointwise-cost}
 c(x,a,b)+\ln r(x)
 &=-\ln\frac{\exp[-c(x,a,b)]}{r(x)}\notag\\
 &\ge-\ln W_r(a,b).
\end{align}
Combining~\eqref{eq:sourceKL}
and~\eqref{eq:dual-pointwise-cost} with
\eqref{eq:functional}, and then expanding mutual
information, yields
\begin{align}\label{eq:dualfirst}
 \F_c(P)
 &\ge I_P(A;B)
   +\E_P[c(X,A,B)+\ln r(X)]\notag\\
 &\ge I_P(A;B)-\E_P\ln W_r(A,B)\notag\\
 &=\sum_aP_A(a)\sum_bP_{B\mid A=a}(b)
   \ln\frac{P_{B\mid A=a}(b)}
            {P_B(b)W_r(a,b)}.
\end{align}
Here and below, conditional distributions are used only
for $a$ with $P_A(a)>0$, and zero-probability
summands are omitted.

The denominator in the last line
of~\eqref{eq:dualfirst} need not sum to one
as a function of $b$.
For each $a\in\A$, define its normalizing constant
and the corresponding probability vector by
\begin{equation}\label{eq:dual-comparison-distribution}
 \begin{aligned}
 s_a
 &:=\sum_{b\in\B}P_B(b)W_r(a,b),\\
 \widetilde v_a(b)
 &:=\frac{P_B(b)W_r(a,b)}{s_a}.
 \end{aligned}
\end{equation}
Every entry of $W_r$ is finite and strictly
positive. Since $P_B$ is a probability vector,
$s_a$ is therefore finite and strictly positive,
and $\widetilde v_a$ sums to one.

Moreover, for every $a$ with $P_A(a)>0$,
\begin{equation}\label{eq:dual-support-inclusion}
 \supp(P_{B\mid A=a})
 \subseteq\supp(P_B)
 =\supp(\widetilde v_a).
\end{equation}
Indeed, $P_{B\mid A=a}(b)>0$ implies
$P_{AB}(a,b)>0$, and hence $P_B(b)>0$.
Thus the conditional relative entropy with
respect to $\widetilde v_a$ is well defined
and finite. This remains true when $P_B$ lies
on the boundary of its probability simplex.

Using
$P_B(b)W_r(a,b)=s_a\widetilde v_a(b)$,
the inner sum in~\eqref{eq:dualfirst} becomes
\begin{align}\label{eq:dualconditionalKL}
 &\sum_bP_{B\mid A=a}(b)
   \ln\frac{P_{B\mid A=a}(b)}
            {P_B(b)W_r(a,b)}\notag\\
 &=\sum_bP_{B\mid A=a}(b)
   \ln\frac{P_{B\mid A=a}(b)}
            {\widetilde v_a(b)}
   -\ln s_a\notag\\
 &=\KL(P_{B\mid A=a}\Vert\widetilde v_a)
   -\ln s_a\notag\\
 &\ge-\ln s_a.
\end{align}
The normalization term is $-\ln s_a$ because
$\sum_bP_{B\mid A=a}(b)=1$.

Averaging~\eqref{eq:dualconditionalKL} with respect
to $P_A$ gives
\begin{align}\label{eq:dual-averaged-bound}
 \F_c(P)
 &\ge-\sum_aP_A(a)\ln s_a\notag\\
 &\ge-\ln\max_{a\in\A}s_a\notag\\
 &=-\ln\left(
   \max_{a\in\A}\sum_{b\in\B}P_B(b)W_r(a,b)
   \right).
\end{align}
For the second inequality, use
$s_a\le\max_{a'}s_{a'}$ and the fact that
$-\ln s$ is decreasing.
Taking the maximum over the entire alphabet
$\A$ removes the remaining dependence on $P_A$.
This proves~\eqref{eq:dualbound}.

Finally, assume the sufficient condition in the
lemma. Given any joint distribution $P$, take $v=P_B$
and choose a corresponding vector $r$ satisfying
\eqref{eq:dualsufficient}.
Applying~\eqref{eq:dualbound} with this vector gives
\begin{equation}\label{eq:dual-global-conclusion}
 \F_c(P)
 \ge-\ln\left(\max_a\sum_bv_bW_r(a,b)\right)
 \ge-\ln e^{-K}
 =K.
\end{equation}
Since $P$ was arbitrary, this establishes
\eqref{eq:globalhyp}.
\end{proof}

The order of quantifiers in
\eqref{eq:dualsufficient} is important.
For each reconstruction marginal $v$, a single
vector $r$ must satisfy the inequalities for
every $a\in\A$.
That vector then certifies the same lower bound
for every joint distribution having $B$-marginal $v$,
regardless of its source marginal or conditional
distributions.
The vector $r$ may vary with $v$; neither a
single choice for the whole simplex nor a
continuous choice is required.

This flexibility permits a finite certificate
based on a subdivision of the marginal simplex.
For the ternary example, the simplex has two
independent coordinates.
We use a finite dyadic subdivision and assign
to each retained box either a constant positive
probability vector $r$ or an affine positive
probability vector depending on the marginal
coordinates.

For a constant choice of $r$, each row sum
$\sum_bv_bW_r(a,b)$ is affine in those coordinates.
Its maximum over a box can therefore be checked
at the corners.
For an affine choice of $r$, the row sums are
bounded throughout the box using the estimates
developed in Appendix~\ref{app:certificate}.
For the ternary example, these checks are performed
with the base cost $c_0$ defined
in~\eqref{eq:basec}.
In both cases, they verify~\eqref{eq:dualsufficient},
with $c=c_0$, at every point of the box.


The appendix also verifies that the retained
boxes cover the required interior domain.
Any remaining joint distributions whose reconstruction
marginals lie on an uncovered boundary are
handled by continuity of $\F_{c_0}$ on the finite
joint-probability simplex: mix such a distribution with
a full-support distribution, apply the certified bound
to the mixture, and let the mixing weight tend
to zero.
This step requires no convergence of the
chosen certificate vectors $r$.
Together, the coverage verification, the bounds
on entire boxes, and this continuity argument
establish~\eqref{eq:basecertificate} for the
base cost $c_0$.
The cost comparison in
Section~\ref{subsec:ternary} then transfers this
bound to the desired cost $c$, yielding
\eqref{eq:globalhyp}.

\subsection{The Ternary Example: Exact Data and Certified Separation}\label{subsec:ternary}
We now verify every ingredient of Theorem~\ref{thm:nontight} for~\eqref{eq:ternarydata}. The reference distribution has nine positive atoms, with $X=f(A,B)$ and
\begin{equation}\label{eq:qtable}
 q_{AB}=\frac1{2000}\begin{pmatrix}226&417&278\\107&250&80\\80&313&249\end{pmatrix},
 \qquad
 f=\begin{pmatrix}0&0&1\\0&2&1\\1&1&1\end{pmatrix}.
\end{equation}
Rows and columns are in the order $0,1,2$. The source probabilities follow by collecting the cells with the same $f$ value:
\begin{equation}\label{eq:qsourcecheck}
 \begin{aligned}
 q_X(0)&=(226+417+107)/2000=3/8,\\
 q_X(1)&=(278+80+80+313+249)/2000=1/2,\\
 q_X(2)&=250/2000=1/8.
 \end{aligned}
\end{equation}
The distortion sums are
\begin{subequations}\label{eq:qcostcheck}
\begin{align}
 \E_q d_1(X,A)
 &=\frac{226+417+107+278+3\cdot80}{2000}\notag\\
 &=\frac{317}{500},\label{eq:qD1}\\
 \E_q d_2(X,B)
 &=\frac{2(226+107)+3\cdot417+3\cdot80+313}{2000}
   \notag\\
 &=\frac{247}{200}.\label{eq:qD2}
\end{align}
\end{subequations}
All terms omitted from these sums have zero cost. The distribution $q$ is an exact rational reference distribution, not an asserted exact optimizer.

Index its atoms $z_i=(f(a,b),a,b)$ by $(a,b)$ in lexicographic order $00,01,02,10,11,12,20,21,22$. Define a symmetric rational matrix $H$ by
\begingroup\setlength{\arraycolsep}{1.9pt}
\begin{equation}\label{eq:Hmatrix}
 100H=\begin{pmatrix}
 73&-27&-36&99&-1&-10&84&-16&-27\\
 -27&-21&23&-1&5&48&-16&-10&32\\
 -36&23&-38&-10&47&-13&-28&30&-29\\
 99&-1&-10&86&-13&-23&56&-44&-55\\
 -1&5&47&-13&-3&34&-45&-39&2\\
 -10&48&-13&-23&34&-25&-57&2&-58\\
 84&-16&-28&56&-45&-57&100&0&-11\\
 -16&-10&30&-44&-39&2&0&6&47\\
 -27&32&-29&-55&2&-58&-11&47&-12
 \end{pmatrix}.
\end{equation}
\endgroup
With $q_i=q(z_i)$, double-center this matrix:
\begin{equation}\label{eq:doublecenter}
 \begin{gathered}
 m_i=\sum_jq_jH_{ij},\qquad \bar m=\sum_iq_im_i,\\
 h_{ij}=H_{ij}-m_i-m_j+\bar m.
 \end{gathered}
\end{equation}
Indeed, summing the last expression against $q_j$ gives $m_i-m_i-\bar m+\bar m=0$. Symmetry gives the column identities. Exact rational evaluation gives
\begin{equation}\label{eq:hmax}
 \max_{i,j}|h_{ij}|=1.0005840925.
\end{equation}
Use $\varepsilon=1/4$ in~\eqref{eq:pm}. Equation~\eqref{eq:hmax} proves positivity, while~\eqref{eq:doublecenter} proves the marginal identities and~\eqref{eq:pm_average} proves the required product source marginal. Each coordinate still has $X_t=f(A_t,B_t)$, so the pair of side codewords already determines $X^2$; no additional central refinement is needed for this witness.

For the single-letter bound, choose
\begin{equation}\label{eq:ternarymultipliers}
 \begin{gathered}
 \alpha=\beta=\frac14,\qquad K=-0.80894367,\\
 \lambda=(0.75,0.36046649,-1.11642628).
 \end{gathered}
\end{equation}
We verify~\eqref{eq:globalhyp} through a certificate for the following simpler base costs:
\begin{subequations}\label{eq:basecosts}
\begin{align}
 D&=\begin{pmatrix}4&0&0\\0&1&3\\4&4&0\end{pmatrix},\qquad
 E=\begin{pmatrix}0&4&1\\3&0&1\\4&4&0\end{pmatrix},\label{eq:baseDE}\\
 \lambda^0&=(0,0.36046649,-1.11642628),\label{eq:baselambda}\\
 c_0(x,u,v)&=\tfrac14[D(x,u)+E(x,v)]-\lambda^0(x).\label{eq:basec}
\end{align}
\end{subequations}
The certificate supplied with this paper proves
\begin{equation}\label{eq:basecertificate}
 \F_{c_0}(P)\ge-0.80894367\quad\text{for every distribution }P_{XUV}.
\end{equation}
It consists of $7{,}037$ boxes, of which $5{,}943$ use a constant vector $r$ and $1{,}094$ use an affine vector. Each box and the complete covering are checked with rational arithmetic and outward-rounded, $160$-bit interval arithmetic as specified in Appendix~\ref{app:certificate}. No claim about the global optimum is inferred from a local optimizer or a sampled grid.

To transfer~\eqref{eq:basecertificate}, relabel the two reconstruction alphabets by
\begin{equation}\label{eq:permutations}
 \begin{aligned}
 (\sigma_1(0),\sigma_1(1),\sigma_1(2))&=(2,0,1),\\
 (\sigma_2(0),\sigma_2(1),\sigma_2(2))&=(0,2,1).
 \end{aligned}
\end{equation}
Entrywise comparison of~\eqref{eq:ternaryd} and~\eqref{eq:baseDE} gives
\begin{subequations}\label{eq:costtransfer}
\begin{align}
 d_1(x,\sigma_1(u))&\ge D(x,u)+\one\{x=0\},\label{eq:transfer1}\\
 d_2(x,\sigma_2(v))&\ge E(x,v)+2\one\{x=0\}.\label{eq:transfer2}
\end{align}
\end{subequations}
Since $\lambda(x)=\lambda^0(x)+\tfrac34\one\{x=0\}$, dividing the sum of~\eqref{eq:costtransfer} by four gives
\begin{equation}\label{eq:pointwisecost}
 c(x,\sigma_1(u),\sigma_2(v))\ge c_0(x,u,v).
\end{equation}
For any distribution of $(X,A,B)$, put $U=\sigma_1^{-1}(A)$ and $V=\sigma_2^{-1}(B)$. These bijections preserve mutual information and do not change $X$. Taking expectations in~\eqref{eq:pointwisecost} proves $\F_c(P_{XAB})\ge\F_{c_0}(P_{XUV})\ge K$. This establishes~\eqref{eq:globalhyp} for the symmetric matrices.

Let
\begin{equation}\label{eq:Lvalue}
 \begin{aligned}
 L&=2H(p)+\ip\lambda p+K-\tfrac14(D_1+D_2),\\
 R_0&=H(p)+I_q(A;B).
 \end{aligned}
\end{equation}
For the source in~\eqref{eq:ternaryp}, $H(p)=2\ln2-\tfrac38\ln3$ and $\ip\lambda p=0.32192996$. Thus the lower bound has the particularly simple exact expression
\begin{equation}\label{eq:Lexact}
 L=4\ln2-\frac34\ln3-0.95426371.
\end{equation}
The following intervals have rational decimal endpoints; each contains the exact expression indicated:
\begin{subequations}\label{eq:intervals}
\begin{align}
 R_0&\in[0.99436648099993579503,\notag\\[-2pt]
 &\hspace{15mm}0.99436648099993579504],\label{eq:R0interval}\\
 L&\in[0.99436579573869896912,\notag\\[-2pt]
 &\hspace{15mm}0.99436579573869896913],\label{eq:Linterval}\\
 S_2&\in[0.99436456864635033319,\notag\\[-2pt]
 &\hspace{15mm}0.99436456864635033320].\label{eq:S2interval}
\end{align}
\end{subequations}
The first and third are entropy evaluations of~\eqref{eq:qtable} and~\eqref{eq:pm}; the second evaluates the explicit expression~\eqref{eq:Lvalue}. Together with the separately proved inequality $S_\ZB\ge L$, they imply~\eqref{eq:ternaryseparation}. More precisely,
\begin{equation}\label{eq:gapinterval}
 \begin{aligned}
 L-S_2\in[&0.00000122709234863592,\\[-2pt]
 &0.00000122709234863593].
 \end{aligned}
\end{equation}
Thus~\eqref{eq:strictcriterion} holds. For orientation, the two quantities in that condition are
\begin{equation}\label{eq:etaDeltaapprox}
 \begin{aligned}
 \eta&\approx6.8526123683\times10^{-7},\\
 \Delta_{1/4}&\approx-1.9123535855\times10^{-6}.
 \end{aligned}
\end{equation}
The finite improvement exceeds the gap between the reference distribution and the certified global lower bound.

The quadratic coefficient is also strictly negative. It can be evaluated without logarithms by grouping equal values of $V$ in~\eqref{eq:hVdef}; explicitly,
\begin{equation}\label{eq:projectionnormfinite}
 \norm{h_V}_2^2
 =
 \sum_{v,w\in\supp(q_V)}
 \frac{
   \left(
    \sum_{\substack{i,j:\\
          V(z_i)=v,\;V(z_j)=w}}
       q_iq_jh_{ij}
   \right)^2
 }{q_V(v)q_V(w)}.
\end{equation}
Substitution into~\eqref{eq:kappa} gives
\begin{equation}\label{eq:kappanumerical}
 \kappa(h)\approx-2.28493421282629\times10^{-4}.
\end{equation}
This explains the direction of the improvement, but the proof of the numerical gap uses the exact finite-$\varepsilon$ entropies in~\eqref{eq:intervals}, not a truncated Taylor expansion.

There is a further structural check.
For this same rational reference distribution, the one-letter
quadratic form on the left of~\eqref{eq:oneletterHessian}
is strictly positive for every nonzero zero-mean
direction. Appendix~\ref{subsec:LDL} verifies this
by an exact rational factorization.
The argument in the proof of Lemma~\ref{lem:rankone}
therefore gives $\kappa(g\otimes g)\ge0$ for every
$g\in L^2_0(q)$, whereas the displayed general
centered perturbation satisfies $\kappa(h)<0$.
This conclusion concerns the quadratic coefficient
only; it does not rule out improvements along
identical product directions at finite perturbation
sizes. Nor does the positive one-letter second
variation establish stationarity or exact
optimality of $q$.

One can exhibit a concrete rate pair as well as a sum. Direct evaluation gives
\begin{equation}\label{eq:ternaryindividuals}
 \begin{aligned}
 \tfrac12I(X^2;W,A^2)&<0.479526,\\
 \tfrac12I(X^2;W,B^2)&<0.345399.
 \end{aligned}
\end{equation}
Both are below $S_2/2$. Hence the symmetric rate pair $(S_2/2,S_2/2)$ is achievable at the unequal side distortions~\eqref{eq:ternarytargets}. For example, the exact decimal pair
\begin{equation}\label{eq:explicitpair}
 (R_1,R_2)=(0.497182284324,\ 0.497182284324)
\end{equation}
lies in the operational region and outside the one-letter ZB region. The small upward rounding in~\eqref{eq:explicitpair} preserves a sum-rate gap exceeding $\smallgap$.

The same construction and certificate give an entire family of symmetric distortion matrices. Replace~\eqref{eq:ternaryd} by
\begin{equation}\label{eq:ternaryfamily}
 \begin{gathered}
 d_1=\begin{pmatrix}1&1&a_1\\1&3&0\\a_1&0&b_1\end{pmatrix},\quad
 d_2=\begin{pmatrix}2&3&a_2\\3&1&0\\a_2&0&b_2\end{pmatrix},\\
 a_1\ge5,\quad b_1\ge4,\quad a_2\ge6,\quad b_2\ge4.
 \end{gathered}
\end{equation}
No reference atom in~\eqref{eq:qtable} uses one of the four variable entries. The distortions of the reference and block distributions therefore remain~\eqref{eq:ternarytargets}. The two entrywise inequalities~\eqref{eq:costtransfer} remain valid under exactly the displayed lower bounds, so the same lower bound $L$ applies. This proves the same strict separation for every member of~\eqref{eq:ternaryfamily}.

\subsection{Scope of the Counterexample}
The proof rules out universal one-letter ZB optimality, but does not determine the optimal two-letter region or the operational region of the ternary source. The strict gap also persists for a sufficiently small positive central Hamming distortion. To verify this, let the central reconstruction be $C\in\X$ with error probability at most $D_0\le1-1/|\X|$. The general refinement form of the ZB sum bound contains $I(X;A,B,C\mid W)$ instead of $H(X\mid W)$. Since
\begin{equation}\label{eq:centralFano}
 H(X\mid W,A,B,C)\le H(X\mid C)
 \le\hb(D_0)+D_0\ln(|\X|-1),
\end{equation}
the proof of~\eqref{eq:supportlower} gives a lower bound $L-\hb(D_0)-D_0\ln(|\X|-1)$ on this larger ZB region. The lossless block construction is still feasible. For the ternary example, $D_0=10^{-8}$ satisfies
\begin{equation}\label{eq:positived0}
 \hb(10^{-8})+10^{-8}\ln2<2.012\times10^{-7}<L-S_2.
\end{equation}
Thus the separation is not confined to the exactly lossless central boundary.


\section{Conclusion}\label{sec:conclusion}
We have established two distinct facts about the
single-letter ZB region. First, it can equal the
operational rate region while the EGC region is
strictly smaller. Theorem~\ref{thm:tight} identifies
a class of list-reconstruction problems generated
by mixtures of uniform source grids and gives an
exact compatibility criterion for whether EGC
attains the same marginally optimal corner.
The six-symbol example makes this distinction
quantitative through complete characterizations
of both rate regions.

The common-description mechanism nevertheless has limitations when restricted to a single source letter. Theorem~\ref{thm:nontight} gives a general way to certify a two-letter improvement while retaining the exact product source marginal. Its application to symmetric ternary distortion matrices yields a strict, reproducible counterexample to universal ZB tightness. The analysis separates three logically different requirements: a global single-letter bound, a feasible block distribution, and a finite improvement large enough to bridge the certified single-letter slack.

The two results also clarify the role of tensorization. Blocking can recover part of an EGC deficit in a problem where ZB is already optimal, and it can improve ZB itself in a different problem. Nonnegativity of the quadratic coefficient along
every identical product direction does not ensure
its nonnegativity along general centered
two-letter perturbations. It remains of interest to identify structural
assumptions on the source and distortion measures
that guarantee global tensorization.

\appendices
\section{A Finite Certificate for the Global Inequality}\label{app:certificate}
\noindent The files
\href{https://github.com/leoliu-azure/Berger-Zhang-Project/blob/b9c2e22ae1756720f88e729640650619d779e498/global_certificate.json}{\texttt{global\_certificate.json}},
\href{https://github.com/leoliu-azure/Berger-Zhang-Project/blob/b9c2e22ae1756720f88e729640650619d779e498/verify_global.py}{\texttt{verify\_global.py}}, and
\href{https://github.com/leoliu-azure/Berger-Zhang-Project/blob/b9c2e22ae1756720f88e729640650619d779e498/verify_witness.py}{\texttt{verify\_witness.py}}
are available at
\begin{flushleft}
\url{https://github.com/leoliu-azure/Berger-Zhang-Project}.
\end{flushleft}
The repository README lists the required packages and expected output.
Run the commands below from the directory containing the three files.

This appendix gives the mathematical bounds behind~\eqref{eq:basecertificate}
and specifies how the accompanying finite data are checked. The certificate
is a computer-assisted part of the ternary proof. Theorems~\ref{thm:tight}
and~\ref{thm:nontight}, the six-symbol analysis, and the reduction
from~\eqref{eq:basecertificate} to the symmetric matrices are analytical.

\subsection{Domain, Data, and Coverage}
The global certificate is checked with
\begin{flushleft}
\texttt{python3 verify\_global.py}
\end{flushleft}
For the base cost $c_0$ in~\eqref{eq:basec}, write
\begin{equation}\label{eq:appE}
\begin{gathered}
 E_{xab}=e^{-c_0(x,a,b)}, \quad v(t)=(t_0,t_1,1-t_0-t_1),\\
 \mathcal T=\{t\in\mathbb R_+^2:t_0+t_1\le 1\}.
\end{gathered}
\end{equation}
For a strictly positive probability vector $r=(r_0,r_1,r_2)$ on the
source alphabet, define
\begin{equation}\label{eq:appF}
 f_a(t,r)=\sum_{b=0}^2 v_b(t)\max_{0\le x\le 2}\frac{E_{xab}}{r_x}.
\end{equation}
By Lemma~\ref{lem:dual}, a vector $r$ satisfying $f_a(t,r)\le e^{-K}$ for every $a$
certifies~\eqref{eq:basecertificate} for every joint distribution with $B$-marginal $v(t)$. The choice of $r$ may depend on $t$ and must work for all three values of $a$.

The file \texttt{global\_certificate.json} lists the retained boxes of a
dyadic subdivision of $[0,1]^2$. Starting from this square, the verifier
discards a box $[\ell,u]$ if $\ell_0+\ell_1\ge1$. Otherwise it checks
the box if listed and bisects it if unlisted. Each bisection halves the
longer side, choosing coordinate~$0$ when the side lengths agree. The
verifier checks that the recursion terminates at certified or discarded
boxes and that it uses every listed box. All split points are exact
dyadic rationals. Thus the certified boxes cover every $t\in\mathcal T$
with $t_0+t_1<1$.

To extend~\eqref{eq:basecertificate} to $t_0+t_1=1$, let $P$ be a joint distribution whose
$B$-marginal lies on this face, and let $Q$ have full support. For $0<\varepsilon<1$, the
$B$-marginal of $(1-\varepsilon)P+\varepsilon Q$ lies in the covered
set. Letting $\varepsilon\downarrow0$ gives $F_{c_0}(P)\ge K$ by
continuity of $F_{c_0}$ on the finite probability simplex. This argument requires convergence only of the joint distributions.

\subsection{Constant Vectors on a Box}
When a box $[\ell,u]$ uses a constant vector, the verifier reads $r_0$
and $r_1$ as exact dyadic rationals, sets $r_2=1-r_0-r_1$, and checks
that every $r_x$ is positive. For fixed $r$, the maximum over $x$
in~\eqref{eq:appF} is independent of $t$. Thus $f_a(\cdot,r)$ is
affine and satisfies
\begin{equation}\label{eq:constantbox}
 \sup_{t\in[\ell,u]} f_a(t,r)=\max_{t\in\mathcal V} f_a(t,r),
\end{equation}
where $\mathcal V$ is the set of four corners of $[\ell,u]$. The verifier
encloses each $E_{xab}$ by interval exponentiation, then evaluates the
maxima and sums in~\eqref{eq:appF} at the corners. It accepts the
box if every resulting upper endpoint is at most a lower endpoint for
$e^{-K}$. A corner outside $\mathcal T$ can have $v_2(t)<0$. Interval
multiplication retains the correct inequality there, so the test bounds
the affine function on the entire box.

\subsection{Affine Vectors and Taylor Bounds}
For the second type of box, let $t^c=(\ell+u)/2$. The certificate gives
a center value $r$, the coefficients of a $3\times2$ matrix $J$, and a
source index $x_{ab}$ for each pair $(a,b)$. Set
\begin{equation}\label{eq:affinerho}
 \rho_x(t)=r_x+J_{x0}(t_0-t^c_0)+J_{x1}(t_1-t^c_1).
\end{equation}
The verifier sets $r_2=1-r_0-r_1$ and $J_{2i}=-J_{0i}-J_{1i}$, so that
$\sum_x\rho_x(t)=1$ throughout the box. It checks positivity of each
$\rho_x$ at the four corners, which suffices by affineness. For each
$(a,b)$ and $x\ne x_{ab}$, it also checks
\begin{equation}\label{eq:activecheck}
 E_{x_{ab}ab}\,\rho_x(t)-E_{xab}\,\rho_{x_{ab}}(t)>0,
 \qquad t\in\mathcal V.
\end{equation}
The left-hand side is affine in $t$, so the strict inequality holds
throughout the box. Since all denominators are positive, $x_{ab}$ is
the unique maximizer in~\eqref{eq:appF} for the pair $(a,b)$.

Grouping the terms with the same maximizing index, define
\begin{equation}\label{eq:Lax}
 L_{ax}(t)=\sum_{b:\,x_{ab}=x}v_b(t)E_{xab}.
\end{equation}
The function to be bounded on the box is therefore
\begin{equation}\label{eq:faffine}
 \varphi_a(t)=f_a(t,\rho(t))=\sum_x\frac{L_{ax}(t)}{\rho_x(t)}.
\end{equation}
Each summand has an affine numerator and a positive affine denominator.
Writing one such summand as $L/\rho$, let $d_i=\partial_i L$ and
$g_i=\partial_i\rho$. These derivatives are constant. Differentiating
with respect to $t$ gives
\begin{subequations}\label{eq:derivatives}
\begin{align}
 \partial_i(L/\rho)&=\frac{d_i}{\rho}-\frac{Lg_i}{\rho^2},
 \label{eq:firstrational}\\
 \partial_{ij}(L/\rho)&=-\frac{d_i g_j+d_j g_i}{\rho^2}
                  +\frac{2L g_i g_j}{\rho^3}.
 \label{eq:secondrational}
\end{align}
\end{subequations}
Write $d_{ax,i}=\partial_i L_{ax}$, so that the corresponding
denominator derivative is $J_{xi}$. For each $x$, let $\rho_{x,\min}$
be the least corner value of $\rho_x$ and let $L_{ax,\max}$ be the
greatest corner value of $|L_{ax}|$. These bounds hold throughout the
box by affineness. Hence $|\partial_{ij}\varphi_a(t)|\le M_{ij}^{(a)}$
for $i,j\in\{0,1\}$, where~\eqref{eq:secondrational} gives
\begin{equation}\label{eq:hessianbound}
 M_{ij}^{(a)}=\sum_x\left[
 \frac{|d_{ax,i}J_{xj}|+|d_{ax,j}J_{xi}|}{\rho_{x,\min}^2}
 +\frac{2L_{ax,\max}|J_{xi}J_{xj}|}{\rho_{x,\min}^3}\right].
\end{equation}
Let $s_i=(u_i-\ell_i)/2$. Taylor's formula along the segment from $t^c$
to $t$, together with $|t_i-t_i^c|\le s_i$, yields
\begin{equation}\label{eq:taylorbox}
 \varphi_a(t)\le\varphi_a(t^c)
 +\sum_{i=0}^1|\partial_i\varphi_a(t^c)|s_i
 +\tfrac12\sum_{i,j=0}^1 M_{ij}^{(a)}s_i s_j.
\end{equation}
Since $\rho(t^c)=r$, the first term is $f_a(t^c,r)$. The verifier
evaluates the right-hand side by interval arithmetic for each $a$. If
all three upper endpoints are at most a lower endpoint for $e^{-K}$,
then~\eqref{eq:taylorbox} certifies the entire box.

\subsection{Verification Files and Numerical Enclosures}

Run the following commands to reproduce the checks described below.
\begin{flushleft}
\texttt{python3 verify\_global.py}\\
\texttt{python3 verify\_witness.py}
\end{flushleft}

The first command reads \texttt{global\_certificate.json} and checks
the dyadic subdivision. For each retained box it checks normalization and positivity,
then applies~\eqref{eq:constantbox} or~\eqref{eq:taylorbox}. For an affine box it also checks the active
indices in~\eqref{eq:activecheck}. The stored hexadecimal coefficients represent exact
binary rationals. The script uses rational arithmetic for these data and
160-bit interval arithmetic in \texttt{mpmath}~\cite{mpmath} for the numerical
bounds. It accepts a box when the upper endpoint of its bound is at most the
lower endpoint for $e^{-K}$. The numbers of certified boxes are
\begin{equation}\label{eq:leafcounts}
  N_{\mathrm{constant}}=5943,\quad N_{\mathrm{affine}}=1094,\quad
  N_{\mathrm{total}}=7037.
\end{equation}
The certificate was generated with Python~3.12, NumPy~2.3.5,
SciPy~1.17.0, and mpmath~1.3.0. The floating-point optimizer proposes
boxes and coefficients only during generation. The verification uses the
stored data directly.

The second command constructs the ternary distributions $P_+$ and $P_-$ from the
rational data $q$ and $h$. It verifies that each distribution is positive, sums to
one, and has both coordinate marginals equal to $q$. It also checks
$(P_++P_-)/2=q\otimes q$, the side distortions, and the cost transfer. For each rational probability vector $v$, the script evaluates
\begin{equation}\label{eq:entropyinterval}
  H(v)=-\sum_{i:\,v_i>0} v_i\ln v_i
\end{equation}
using interval arithmetic. Substitution in~\eqref{eq:pairrateexpand} and~\eqref{eq:Lvalue} gives the
rate enclosures in~\eqref{eq:intervals} and the strictly positive gap $L-S_2$ in~\eqref{eq:gapinterval},
measured in nats per source symbol. For the six-symbol example in
Section~\ref{subsec:sixblock}, the script enumerates all 36 ordered source pairs at
$t=5/12$, checks the corresponding multiplicities in Table~\ref{tab:atoms}, and
recovers the sum rate in~\eqref{eq:ublockvalue}.

\subsection{An Exact Check of One-Letter Second-Order Stability}\label{subsec:LDL}

We verify the second-order claim in Section~\ref{subsec:ternary} for the reference distribution
in~\eqref{eq:qtable}. Write its nine support points as $z_0,\ldots,z_8$, let
$q_i=q(z_i)$, and define
\begin{equation}\label{eq:rationalbasis}
  g_k(z_i)=\frac{\mathbf{1}\{i=k\}}{q_k}
           -\frac{\mathbf{1}\{i=8\}}{q_8},
  \qquad k=0,\ldots,7.
\end{equation}
Each $g_k$ has mean zero under $q$. On the first eight support points
these functions form a diagonal matrix with nonzero diagonal entries,
so they form a basis of the eight-dimensional space $L^2_0(q)$.

For $V\in\{X,A,B\}$, the inner product
$\langle\Pi_V g_k,\Pi_V g_\ell\rangle_q$ of the conditional
expectations is
\begin{equation}\label{eq:basisprojection}
  B_V(k,\ell)=
  \sum_{v\in\operatorname{supp}(q_V)}
  \frac{\displaystyle\sum_{\substack{i,j:\,V(z_i)=v\\ V(z_j)=v}}
            q_iq_j g_k(z_i)g_\ell(z_j)}
       {q_V(v)}.
\end{equation}
Thus the one-letter quadratic form in~\eqref{eq:oneletterHessian} has the rational symmetric
matrix
\begin{equation}\label{eq:stabilitymatrix}
  \begin{aligned}
  T_{k\ell}={}&\sum_i q_i g_k(z_i)g_\ell(z_i)+B_X(k,\ell)\\
              &{}-B_A(k,\ell)-B_B(k,\ell).
  \end{aligned}
\end{equation}

The script \texttt{verify\_witness.py} computes the unit lower
triangular factor $L$ and diagonal pivots $d_k$ by rational arithmetic.
Starting with $L_{kk}=1$ and $L_{ik}=0$ for $i<k$, it evaluates
\begin{subequations}\label{eq:LDLrecursion}
\begin{align}
  d_k &= T_{kk}-\sum_{j<k} L_{kj}^2 d_j,\label{eq:LDLdiag}\\
  L_{ik} &= \frac{T_{ik}-\sum_{j<k}L_{ij}L_{kj}d_j}{d_k},
               \qquad i>k.\label{eq:LDLoff}
\end{align}
\end{subequations}
It checks every entry of $T=L\operatorname{diag}(d_0,\ldots,d_7)L^{\mathsf T}$
and verifies the componentwise bounds
\begin{equation}\label{eq:LDLpositive}
  (d_0,\ldots,d_7)>(8,4,8,7,8,16,6,1/4)>0.
\end{equation}
All pivots are positive, so the one-letter second variation is strictly
positive on every nonzero direction in $L^2_0(q)$. The argument of
Lemma~1 then gives $\kappa(g\otimes g)\geq 0$ for every such $g$.
For the centered two-letter perturbation $h$ in Section~\ref{subsec:ternary}, the same
script evaluates~\eqref{eq:kappa} in rational arithmetic and obtains $\kappa(h)<0$.

\section*{Acknowledgment}
The work of Jun Chen was supported in part by a grant of access to OpenAI models through the ChatGPT for Academic Researchers program; in particular, GPT-6 Astra was used to assist with manuscript editing. 
Yi Liu used GPT-6 Astra to assist in constructing the ternary example presented in this paper; an alternative example was previously found by Chris Brolin.



\begin{thebibliography}{99}
\bibitem{WWZ} J.~K. Wolf, A.~D. Wyner, and J. Ziv, ``Source coding for multiple descriptions,'' \emph{Bell Syst. Tech. J.}, vol.~59, no.~8, pp.~1417--1426, Oct. 1980.
\bibitem{Goyal} V.~K. Goyal, ``Multiple description coding: Compression meets the network,'' \emph{IEEE Signal Process. Mag.}, vol.~18, no.~5, pp.~74--93, Sep. 2001.
\bibitem{EGC} A. El Gamal and T.~M. Cover, ``Achievable rates for multiple descriptions,'' \emph{IEEE Trans. Inf. Theory}, vol.~28, no.~6, pp.~851--857, Nov. 1982.
\bibitem{ZB} Z. Zhang and T. Berger, ``New results in binary multiple descriptions,'' \emph{IEEE Trans. Inf. Theory}, vol.~33, no.~4, pp.~502--521, Jul. 1987.
\bibitem{Wang} J. Wang, J. Chen, L. Zhao, P. Cuff, and H. Permuter, ``On the role of the refinement layer in multiple description coding and scalable coding,'' \emph{IEEE Trans. Inf. Theory}, vol.~57, no.~3, pp.~1443--1456, Mar. 2011.
\bibitem{VKG} R. Venkataramani, G. Kramer, and V.~K. Goyal, ``Multiple description coding with many channels,'' \emph{IEEE Trans. Inf. Theory}, vol.~49, no.~9, pp.~2106--2114, Sep. 2003.
\bibitem{Ozarow} L. Ozarow, ``On a source-coding problem with two channels and three receivers,'' \emph{Bell Syst. Tech. J.}, vol.~59, no.~10, pp.~1909--1921, Dec. 1980.
\bibitem{Ahlswede} R. Ahlswede, ``The rate-distortion region for multiple descriptions without excess rate,'' \emph{IEEE Trans. Inf. Theory}, vol.~31, no.~6, pp.~721--726, Nov. 1985.
\bibitem{FuYeung} F.-W. Fu and R.~W. Yeung, ``On the rate-distortion region for multiple descriptions,'' \emph{IEEE Trans. Inf. Theory}, vol.~48, no.~7, pp.~2012--2021, Jul. 2002.
\bibitem{ZB95} Z. Zhang and T. Berger, ``Multiple description source coding with no excess marginal rate,'' \emph{IEEE Trans. Inf. Theory}, vol.~41, no.~2, pp.~349--357, Mar. 1995.
\bibitem{Song} L. Song, S. Shao, and J. Chen, ``A lower bound on the sum rate of multiple description coding with symmetric distortion constraints,'' \emph{IEEE Trans. Inf. Theory}, vol.~60, no.~12, pp.~7547--7567, Dec. 2014.
\bibitem{PPR1}
S.~S.~Pradhan, R.~Puri, and K.~Ramchandran,
``$n$-channel symmetric multiple descriptions---Part~I:
$(n,k)$ source--channel erasure codes,''
\emph{IEEE Trans. Inf. Theory},
vol.~50, no.~1, pp.~47--61, Jan.~2004.

\bibitem{PPR2}
R.~Puri, S.~S.~Pradhan, and K.~Ramchandran,
``$n$-channel symmetric multiple descriptions---Part~II:
An achievable rate-distortion region,''
\emph{IEEE Trans. Inf. Theory},
vol.~51, no.~4, pp.~1377--1392, Apr.~2005.

\bibitem{TianChen}
C.~Tian and J.~Chen,
``New coding schemes for the symmetric $K$-description problem,''
\emph{IEEE Trans. Inf. Theory},
vol.~56, no.~10, pp.~5344--5365, Oct.~2010.
\bibitem{CMS} K.~B. Viswanatha, E. Akyol, and K. Rose, ``Combinatorial message sharing and a new achievable region for multiple descriptions,'' \emph{IEEE Trans. Inf. Theory}, vol.~62, no.~2, pp.~769--792, Feb. 2016.
\bibitem{Shirani}
F. Shirani and S.~S. Pradhan,
``An achievable rate-distortion region for multiple
descriptions source coding based on coset codes,''
\emph{IEEE Trans. Inf. Theory},
vol.~64, no.~5, pp.~3781--3809, May 2018.
\bibitem{NXY} C. Nair, L. Xia, and M. Yazdanpanah, ``Sub-optimality of the Han--Kobayashi achievable region for interference channels,'' in \emph{Proc. IEEE Int. Symp. Inf. Theory}, Hong Kong, 2015, pp.~2416--2420.
\bibitem{Nair} C. Nair, ``On Marton's achievable region: Local tensorization for product channels with a binary component,'' in \emph{Proc. Inf. Theory Appl. Workshop}, San Diego, CA, USA, 2020, doi: 10.1109/ITA50056.2020.9244997.
\bibitem{HLL} M. Huang, Y. Liu, and Y. Liu, ``Sub-optimality of Marton's inner bound for the two-receiver broadcast channel,'' arXiv:2608.19869, 2026. [Online]. Available: \url{https://arxiv.org/abs/2608.19869}
\bibitem{EGK} A. El Gamal and Y.-H. Kim, \emph{Network Information Theory}. Cambridge, U.K.: Cambridge Univ. Press, 2011, ch.~13.
\bibitem{mpmath} The mpmath development team, ``mpmath: Python library for arbitrary-precision floating-point arithmetic,'' ver.~1.3.0, 2023. [Online]. Available: \url{https://mpmath.org/}
\end{thebibliography}
\end{document}